\documentclass[aps,prl,twocolumn,superscriptaddress,floatfix,letter,longbibliography,10pt]{revtex4-2}

\usepackage{epsfig,amsmath,amssymb,color,amsfonts,physics,microtype}
\usepackage[bookmarks=true,colorlinks,citecolor=red]{hyperref}
\usepackage{dsfont}
\usepackage{wrapfig}
\usepackage{tikz}
\usepackage{mathrsfs}
\usepackage[export]{adjustbox}
\usepackage{soul}
\usepackage{comment}
\usepackage{enumitem}
\usepackage{float}
\usepackage{placeins}
\definecolor{newtext}{rgb}{0,0.55,0}
\begin{document}

\title{Fidelity susceptibility across the long-range Ising phase diagram from Foundation Neural Quantum States}

\author{Ahmedeo Shokry}
\affiliation{CPHT, LIX, CNRS, Inria, \'Ecole polytechnique, Institut Polytechnique de Paris, 91120 Palaiseau, France}
\affiliation{Coll\`ege de France, Universit\'e PSL, 11 place Marcelin Berthelot, 75005 Paris, France}
 
\author{Alessandro Santini}
\altaffiliation{Present address: Pasqal, 24 rue Emile Baudot - 91120 Palaiseau, France}
\affiliation{CPHT, LIX, CNRS, Inria, \'Ecole polytechnique, Institut Polytechnique de Paris, 91120 Palaiseau, France}
\affiliation{Coll\`ege de France, Universit\'e PSL, 11 place Marcelin Berthelot, 75005 Paris, France}

\author{Guido Giachetti}
\affiliation{Laboratoire de Physique de l'\'Ecole Normale Sup\'erieure, CNRS, ENS \& PSL University, Sorbonne Universit\'e, Universit\'e Paris Cit\'e, 75005 Paris, France}

\author{Filippo Vicentini}
\affiliation{CPHT, LIX, CNRS, Inria, \'Ecole polytechnique, Institut Polytechnique de Paris, 91120 Palaiseau, France}
\affiliation{Coll\`ege de France, Universit\'e PSL, 11 place Marcelin Berthelot, 75005 Paris, France}
\affiliation{Mistral AI}

\begin{abstract}
We compute the fidelity susceptibility of the long-range transverse-field Ising chain with respect to both the transverse field $h$ and the interaction exponent $\alpha$, using Foundation Neural Quantum States, which are differentiable in the Hamiltonian parameters. The $h$-susceptibility follows the known finite-size scaling in the mean-field, long-range and short-range regimes. The $\alpha$-susceptibility is largest inside the long-range regime. We show that it is inherited from the $h$-response through the slope of the critical line: for $\alpha\gtrsim3/2$ the quantum geometric tensor approaches a rank-one structure with increasing system size. As a consequence, the critical sensitivity of the ground state depends only on the distance from the critical line.

\end{abstract}

\maketitle

\begin{figure*}
    \centering
    \includegraphics[width=.9\linewidth]{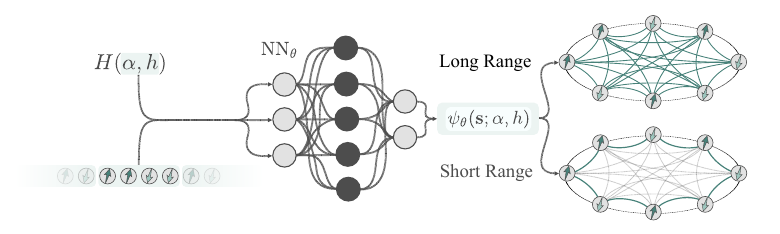}
    \caption{Schematic illustration of the FNQS applied to the LR-TFIM. The spin configuration and the Hamiltonian parameters $(\alpha, h)$ are combined and sent to the neural network $\text{NN}_{\theta}$. The output represents the wavefunction  $\psi_{\theta}(\mathbf{s};\alpha ,h)$ for the input spin state, dynamically conditioned on the specific parameters of the system.}
    \label{fig:network_illustration}
\end{figure*}

\paragraph{Introduction.}---
Quantum phase transitions are accompanied by a closing energy gap, which makes the ground state maximally sensitive to perturbations in the Hamiltonian parameters. 
This sensitivity can be quantified by the fidelity susceptibility~\cite{PhysRevLett.99.095701}, a geometric quantity in parameter space that diverges at criticality and whose scaling encodes universal information about the transition~\cite{PhysRevB.81.064418}. 
In quantum metrology, the fidelity susceptibility is, up to a constant factor, the quantum Fisher information matrix, which bounds the precision with which parameters encoded in a many-body state can be estimated (quantum Cram\'er-Rao bound)~\cite{PhysRevLett.72.3439,nphys1958,RevModPhys.90.035005}. 
Quantum critical points provide a generic metrological resource, exhibiting superextensive scaling governed by critical exponents, witnessing multipartite entanglement~\cite{multipartiteEntanglement_1,multipartiteEntanglement_2}, and approaching the Heisenberg limit via spin squeezing in high dimensions~\cite{RoscildeQCMetrology, RoscildeQCQuantumCorrelation}.
For multiparameter Hamiltonians, however, how the different couplings respond to criticality and whether they retain independent critical enhancement or collapse onto a single relevant direction is determined by the full quantum geometric tensor~\cite{DiFresco2022,Mihailescu2025}.

Long-range interacting quantum systems, characterized by slowly decaying, power-law couplings, $r^{-\alpha}$, offer a rich playground to study these phenomena. This subject has recently attracted renewed attention, largely thanks to the increasing feasibility of experimental implementation within atomic, molecular, and optical (AMO) platforms~\cite{defenu2021longrange}, such as trapped-ion quantum simulators~\cite{Monroe2021,HAFFNER2008155}, Rydberg atom arrays~\cite{saffman2010quantum,Browaeys2020,bernien2017quantum}, dipolar systems~\cite{lahaye2009physics,Yan2013}, and atoms coupled to optical cavities~\cite{Ritsch2013,mivehvar2021cavity}. 

Some of these settings, and in particular the trapped-ion platforms, allow the interaction exponent $\alpha$ itself to be continuously tuned~\cite{defenu2021longrange}, providing direct access~\cite{De2025Nonequilibrium} to a plethora of out-of-equilibrium phenomena~\cite{campa2014physics, Zunkovic2018Dynamical,defenu2024out}, such as metastable phases~\cite{kastner2011diverging,defenu2021metastability,russomanno2017floquet, pizzi2021higher, giachetti2023fractal}, defect scaling~\cite{Puebla2019Quantum, gherardini2024universal}, measurement-induced phase transitions~\cite{muller2022measurement,giachetti2023elusive,delmonte2025measurement}, and anomalous information spreading~\cite{regemortel2016information,tran2020hierarchy,chen2019finite,pappalardi2018scrambling, lerose2020origin,giachetti2023entanglement}. 

Even more interestingly, the possibility of tuning the exponent $\alpha$ gives access to a rich variety of critical behaviors spanning distinct universality classes: the presence of slowly decaying interactions allows, for example, for finite-temperature spontaneous symmetry breaking in low dimensions~\cite{Dyson1969, Thouless1969,anderson1969exact,cardy1981one}. In higher dimensions, the presence of long-range coupling can still affect the short-range spontaneous symmetry breaking, resulting in new, $\alpha$-dependent, universality classes\,\cite{Fisher1972Critical,Sak1973}, which have been investigated through perturbative, conformal and functional renormalization group methods\,\cite{Kosterlitz76,Defenu2015,Defenu2017, Behan2017, Benedetti2025one, pagni2026one}, while the marginal case of two-dimensional $O(2)$-symmetric models poses additional challenges, as the fate of the quasi-long-range ordered phase in the presence of long-range interactions remains debated\,\cite{maghrebi2017continuous,giachetti2021EPL,giachetti2021prl,giachetti2022prb,giachetti2023villain,yao2025nonclassical,xiao2025two,walther2026persistence}. 

Within this context, the long-range transverse-field Ising model (LR-TFIM) provides a prototypical framework to investigate the interplay between interaction range and criticality. In one dimension, it connects the nearest-neighbor chain ($\alpha\rightarrow\infty$), exactly solvable through a mapping to free fermions and belonging to the two-dimensional Ising universality class~\cite{Lieb1961Two,Pfeuty1970One}, to the fully connected limit ($\alpha\rightarrow0$), closely related to the Lipkin-Meshkov-Glick (LMG) model and admitting a collective-spin, mean-field description in the thermodynamic limit~\cite{lipkin1965validity,Meshkov1965Validity,Dusuel2004Finite}. The quantum critical behavior is governed by the short-range Ising fixed point for sufficiently large $\alpha$ and by a Gaussian fixed point for sufficiently small $\alpha$, with an intermediate regime of interacting fixed points and continuously varying critical exponents~\cite{Koffel2012Entanglement,Zhu_2018,Defenu2017}. This makes $\alpha$ a natural parameter for probing how the ground state responds to changes in critical behavior.

While the fidelity susceptibility with respect to standard Hamiltonian couplings, such as the transverse field $h$, has been extensively studied at quantum critical points~\cite{PhysRevLett.99.095701,PhysRevB.81.064418}, its counterpart with respect to $\alpha$ has remained unexplored. This susceptibility, $\chi_{\alpha\alpha}$, probes the sensitivity of the ground state to the interaction \emph{range} rather than its overall strength, through a parameter that modifies the distance dependence of every pairwise coupling and tunes the universality class itself.
It also quantifies how much a critical ground state can reveal about $\alpha$, which in experimental platforms such as trapped ions cannot be measured directly, but is estimated from a power-law fit of the couplings set by the laser and trap parameters~\cite{Monroe2021}.

In this Letter, we show that at criticality, the ground state response to the interaction exponent $\alpha$ is governed by the displacement of the critical line $h_c(\alpha)$. 
For $\alpha\gtrsim 3/2$, the $2 \times 2$ quantum geometric tensor in the $(\alpha, h)$ plane converges towards a rank-one structure as the system size increases, with its nonzero direction normal to the critical line, linking the two susceptibilities to its slope.
This suggests that for parameter estimation, $\alpha$ can be measured through the tilt of the critical line.
We further show that $\chi_{hh}$ follows the expected scaling across the mean-field, long-range and short-range scaling regimes, in agreement with exact limits and with quantum Monte Carlo (QMC)~\cite{Koziol2021}.

To study the finite-size scaling of the fidelity susceptibility we design a new conditioned Foundation Neural Quantum State (FNQS) architecture~\cite{Rende_2025}.
We train a single transformer-based variational ansatz~\cite{vaswani2017attention,Viteritti_2023} to represent the ground state across the entire $(\alpha,h)$ phase diagram~\cite{doi:10.1073/pnas.2605010123,t72h-tkcx}.
Because the wavefunction is analytically differentiable in the Hamiltonian parameters, automatic differentiation yields $\partial_\alpha\psi$ and $\partial_h\psi$ directly, giving the full quantum geometric tensor without finite differences or per-point re-optimization. 

\paragraph{Model.}---
The long-range transverse-field Ising model on a periodic chain of $L$ sites reads
\begin{equation}\label{eq:hamiltonian}
H = - \frac{2J}{\mathcal{N}(\alpha,L)}\sum_{i<j} \frac{1}{|r_{ij}|^{\alpha}} \,\sigma_i^z \sigma_j^z \; - \; h \sum_i \sigma_i^x ,
\end{equation}
where $r_{ij}=\min\{|i-j|, L-|i-j|\}$, $\mathcal{N}(\alpha,L)=\sum_{j\neq i}^{L}r_{ij}^{-\alpha}$ is the Kac normalization\,\cite{kac1969critical}, which ensures that the energy remains extensive for $0 < \alpha \leq 1$. From now on, we set $J=1$. The model interpolates between the nearest-neighbor Ising chain ($\alpha\to\infty$, critical at $h_c=1$) and the fully connected LMG model ($\alpha\to 0$, critical at $h_c=2$)~\cite{lipkin1965validity}.

The model exhibits a quantum phase transition between a ferromagnetic phase ($h < h_c(\alpha)$) and a paramagnetic phase ($h > h_c(\alpha)$), with the critical field $h_c(\alpha)$ depending on the interaction exponent. The nature of the transition is governed by three distinct regimes as a function of $\alpha$~\cite{defenu2021longrange}:
(i)~for $\alpha < \alpha_{\rm mf} = 5/3$ (in $d = 1$), the theory is effectively Gaussian in the infrared, and the criticality is described by mean-field exponents that depend on $\alpha: \nu = 1/(\alpha - 1)$ and a dynamical critical exponent $z = (\alpha - 1)/2 \neq 1$;
(ii)~for $\alpha_{\rm mf} < \alpha < \alpha^*$, the criticality of the system is described by interacting fixed points, continuously varying with $\alpha$, and thus its critical exponents exhibit a continuous dependence on $\alpha$ as well~\cite{Sak1973,Defenu2015};
(iii)~for $\alpha > \alpha^*$, the long-range couplings become irrelevant in the renormalization-group sense, and the transition belongs to the short-range Ising universality class.
The boundary $\alpha^* = 11/4$ (in $d=1$) marks the crossover between long-range and short-range universality and is determined by the Sak criterion $\eta_{\mathrm{SR}} = 2 + d - \alpha^*$~\cite{Sak1973}, where $\eta_{\mathrm{SR}} = 1/4$ is the anomalous dimension of the two-dimensional short-range Ising universality class obtained via the quantum-to-classical mapping. 
Whether the boundary in the quantum chain lies at $\alpha^*=11/4$ or $\alpha^*=3$ remains debated~\cite{Koziol2021,Li2026renormalization}, and is not studied here.
The Kac normalization in Eq.~\eqref{eq:hamiltonian} ensures that the critical field varies smoothly with $\alpha$ around $\alpha=1$. In particular, the region $ 0 < \alpha \leq 1$ in which the energy would become super-extensive without the Kac scaling is known as the \emph{strong-long-range regime}, while the region $1 < \alpha < \alpha^*$ in which the long-range interaction is relevant but would not result in a super-extensive energy is called the \emph{weak-long-range regime}\,\cite{defenu2021longrange}.

\paragraph{Foundation Neural Quantum States.}---
FNQS embed the Hamiltonian parameters $\lambda=(\alpha, h)$ together with the spin degrees of freedom into a single transformer-based variational ansatz (Fig.~\ref{fig:network_illustration}),
\begin{equation}
\psi_{\theta}(\mathbf{s};\lambda)\equiv \psi_{\theta}\!\big(\sigma_1,\dots,\sigma_L;\,\alpha, h\big).
\end{equation}
Training minimizes a global loss averaged 
over $N_\lambda$ couplings $\{\lambda_j\}$, resampled during training,
\begin{equation}
\mathcal{L}(\theta)
=\frac{1}{N_\lambda}\sum_{j=1}^{N_\lambda}\big\langle E_{\rm loc}(\mathbf{s};\lambda_j)\big\rangle_{\mathbf{s}\sim|\psi_\theta(\cdot;\lambda_j)|^2},
\end{equation}
using Stochastic Reconfiguration~\cite{Becca_Sorella_2017} generalized to the multi-Hamiltonian setting. Close to the critical line, however, the ground state changes rapidly with $\lambda$ and Markov chains decorrelate slowly, which makes this region the hardest to learn.
We address this in three ways: (i) the couplings do not enter only at the input, but modulate every transformer block through adaptive layer normalization (adaLN-Zero); (ii) the $\lambda_j$ are drawn from the continuum and concentrated around the critical line; (iii) Markov chains at neighboring couplings exchange their configurations, a parallel tempering in the Hamiltonian parameters that costs a single extra network evaluation per sweep.
Architectural and training details are given in the Supplemental Material, Sec.~\ref{sup:FNQS}.

A central feature of this work is that the wavefunction is \emph{analytically differentiable} with respect to the couplings $\lambda$.
This allows direct access to the quantum geometric tensor in coupling space,
\begin{equation}\label{eq:chi_def}
\chi_{\mu\eta}=\mathrm{Re}\!\left[
\frac{\langle \partial_\mu \psi|\partial_\eta \psi\rangle}{\langle\psi|\psi\rangle}
-\frac{\langle \partial_\mu \psi|\psi\rangle\langle \psi|\partial_\eta \psi\rangle}{\langle\psi|\psi\rangle^{2}}
\right],
\end{equation}
where $\partial_\mu\equiv \partial/\partial \lambda_\mu$. 
We estimate this quantity with Monte Carlo integration over configurations $\mathbf{s}$ sampled from
$p_\theta(\mathbf{s};\lambda)\propto|\psi_\theta(\mathbf{s};\lambda)|^2$ at each $\lambda$, with the derivatives computed by automatic differentiation through the network,
\begin{equation}\label{eq:chi_mc}
\chi_{\mu\eta}=\mathrm{Re}\,[\ \mathbb{E}_{\mathbf{s}\sim p_\theta}\!\big[\Delta O_\mu^*(\mathbf{s})\,\Delta O_\eta(\mathbf{s})\big] ],
\end{equation}
where $O_\mu(\mathbf{s})=\partial_\mu\log\psi_\theta(\mathbf{s};\lambda)$ and $\Delta O_\mu = O_\mu-\mathbb{E}_{p_\theta}[O_\mu]$.
No finite differences or re-optimization are required.
Rather than resampling configurations $\{\mathbf{s}\}$ at every $\lambda$, it is more efficient to sample on a sparse grid and reweight exactly using the FNQS amplitudes (Supplemental Material, Sec.~\ref{sup:mc_est}).

\begin{figure}[t]
\centering
\includegraphics[width=.8\linewidth]{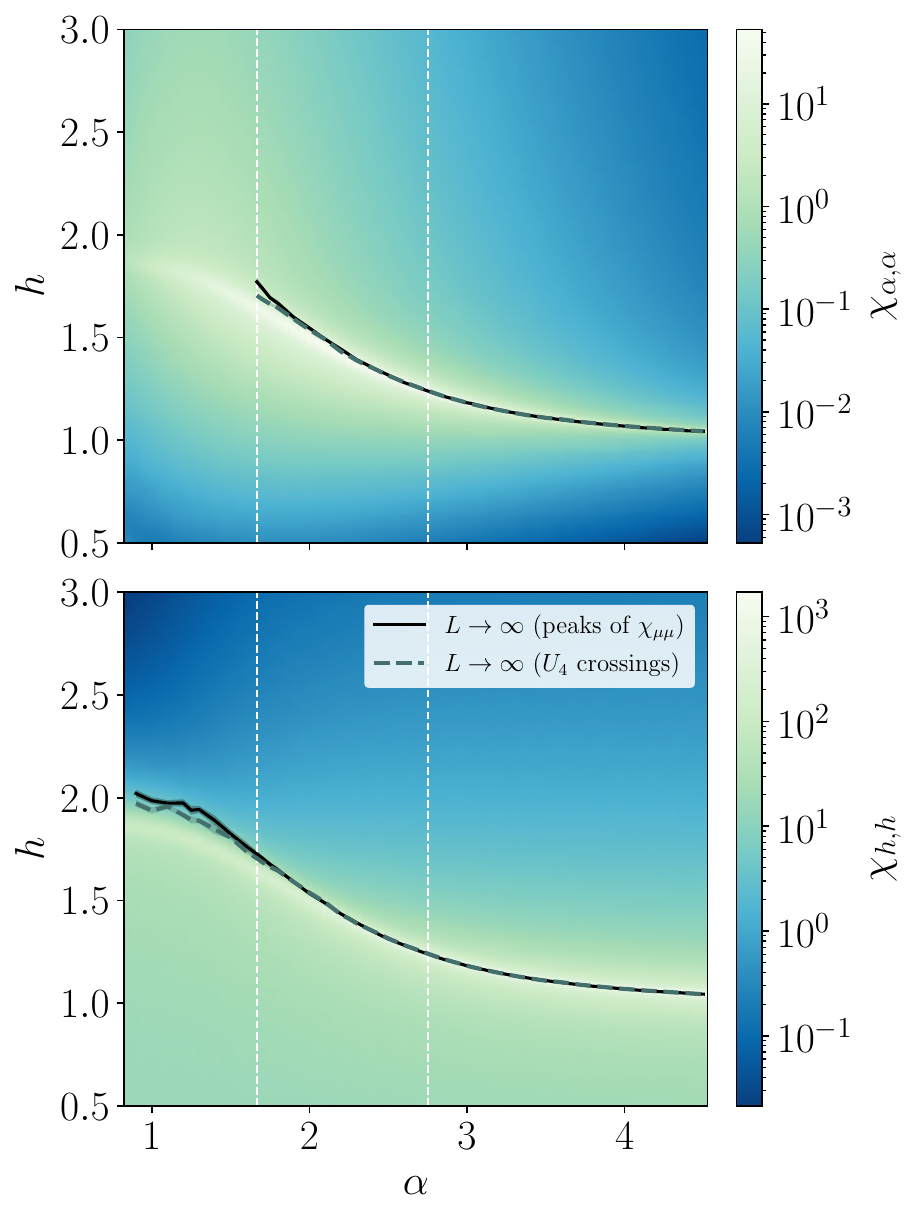}
\caption{Fidelity susceptibilities $\chi_{\alpha\alpha}$ (top) and $\chi_{hh}$ (bottom) across the $(\alpha,h)$ phase diagram at $L=256$ (logarithmic color scale). Both peak along the critical line $h_c(\alpha)$. Along the line the peak height of $\chi_{hh}$ grows monotonically with $\alpha$, while that of $\chi_{\alpha\alpha}$ is largest at $\alpha\simeq2.25$--$2.5$, inside the long-range regime: since $\chi_{\alpha\alpha}\simeq h_c'(\alpha)^2\chi_{hh}$ [Eq.~\eqref{eq:rank1}], it is suppressed where the critical line is flat, at small and at large $\alpha$. Solid lines: $h_c(\alpha)$ extrapolated to $L\to\infty$ from the peaks of $\chi_{\alpha\alpha}$ (top, for $\alpha\geq5/3$) and of $\chi_{hh}$ (bottom); dashed lines: from the crossings of the Binder cumulant (Supplemental Material, Fig.~\ref{fig:S_critical}). On the mean-field side $\alpha<5/3$ both are affected by slow finite-size corrections. Vertical dashed lines: $\alpha=5/3$ and $\alpha^*=11/4$.}
\label{fig:heatmap}
\end{figure}

\paragraph{Scaling theory.}---
The fidelity susceptibility admits the spectral representation
\begin{equation}\label{eq:spectral}
\chi_{\mu\eta}=\sum_{n\neq 0}\frac{\mathrm{Re}[\ \langle \psi_n|\partial_\eta H|\psi_0\rangle \langle \psi_0|\partial_\mu H|\psi_n\rangle ]\ }{(E_n-E_0)^2}.
\end{equation}
For the transverse field, which drives the transition, the standard scaling theory predicts $\chi_{hh}\sim L^{2/\nu}$~\cite{PhysRevB.81.064418}, where $\nu$ is the correlation-length exponent. In the short-range regime $\alpha>\alpha^*$, the transition belongs to the two-dimensional Ising universality class with $\nu=1$, so that $\chi_{hh}\sim L^2$, in agreement with the exact solution of the nearest-neighbor chain~\cite{PhysRevE.87.052131}. For $\alpha_{\rm mf}<\alpha<\alpha^*$, $\nu$ varies continuously with $\alpha$, and so does the exponent. For $\alpha<\alpha_{\rm mf}$, instead, the finite-size scaling is the one of the fully connected model, and $\chi_{hh}\sim L^{4/3}$ as in the LMG model~\cite{PhysRevE.78.032103,GU_2010}.

The susceptibility with respect to the interaction exponent, $\partial_\alpha H\propto\sum_{ij}r_{ij}^{-\alpha}\ln r_{ij}\,\sigma^z_i\sigma^z_j$ is not a simple local term, and its scaling dimension at the long-range fixed point is not known. 
Its scaling can nevertheless be inferred from the fact that the critical field depends on $\alpha$: changing $\alpha$ also moves the system towards or away from the transition. 
Close to the transition, the ground state should then depend on $(\alpha,h)$ mainly through the distance from the critical line, $h-h_c(\alpha)$, so that the singular part of the tensor has rank one and $\chi_{\alpha\alpha}\simeq h_c'(\alpha)^2\chi_{hh}$~\cite{PhysRevLett.99.095701,DiFresco2022}.

\paragraph{Numerical results.}---
We train FNQS on periodic chains of $L=32, 48, 64, 96, 128, 192, 256$ sites, with the couplings sampled continuously over $\alpha\in[0.75, 4.5]$ and $h\in[0.5, 3]$. For each $\alpha$ we locate the maximum $\chi_{\mu\mu}^{\max}$ of $\chi_{\mu\mu}(h)$, at the field $h^*(\alpha,L)$, for both $\mu=\alpha$ and $\mu=h$.

As a consistency check, we first compared the susceptibilities computed with our method against exact diagonalization for $L=24$; then, we verified at the larger sizes that the ground states reproduce the known magnetization curves $\langle M_x\rangle$ and $\langle M_z^2\rangle$ across the full parameter space, interpolating between the exact mean-field and nearest-neighbor limits (Supplemental Material, Fig.~\ref{fig:S_magnetization}).
Finally, we assess the high accuracy of our ground states by showing that the V-score~\cite{Wu_2024}, empirically linked to the relative error, is $\leq10^{-6}$ for the region of interest (see Sec.~\ref{sup:validation} of the Supplemental Material).

The full landscape is shown in Fig.~\ref{fig:heatmap}. Both susceptibilities peak along the critical line $h_c(\alpha)$. Along the line, the peak of $\chi_{hh}$ increases monotonically with $\alpha$, whereas the peak of $\chi_{\alpha\alpha}$ reaches its maximum at $\alpha\simeq2.25-2.5$. We show below that this maximum is inherited from $\chi_{hh}$ and from the slope of the critical line.

\begin{figure}[t]
\centering
\includegraphics[width=\linewidth]{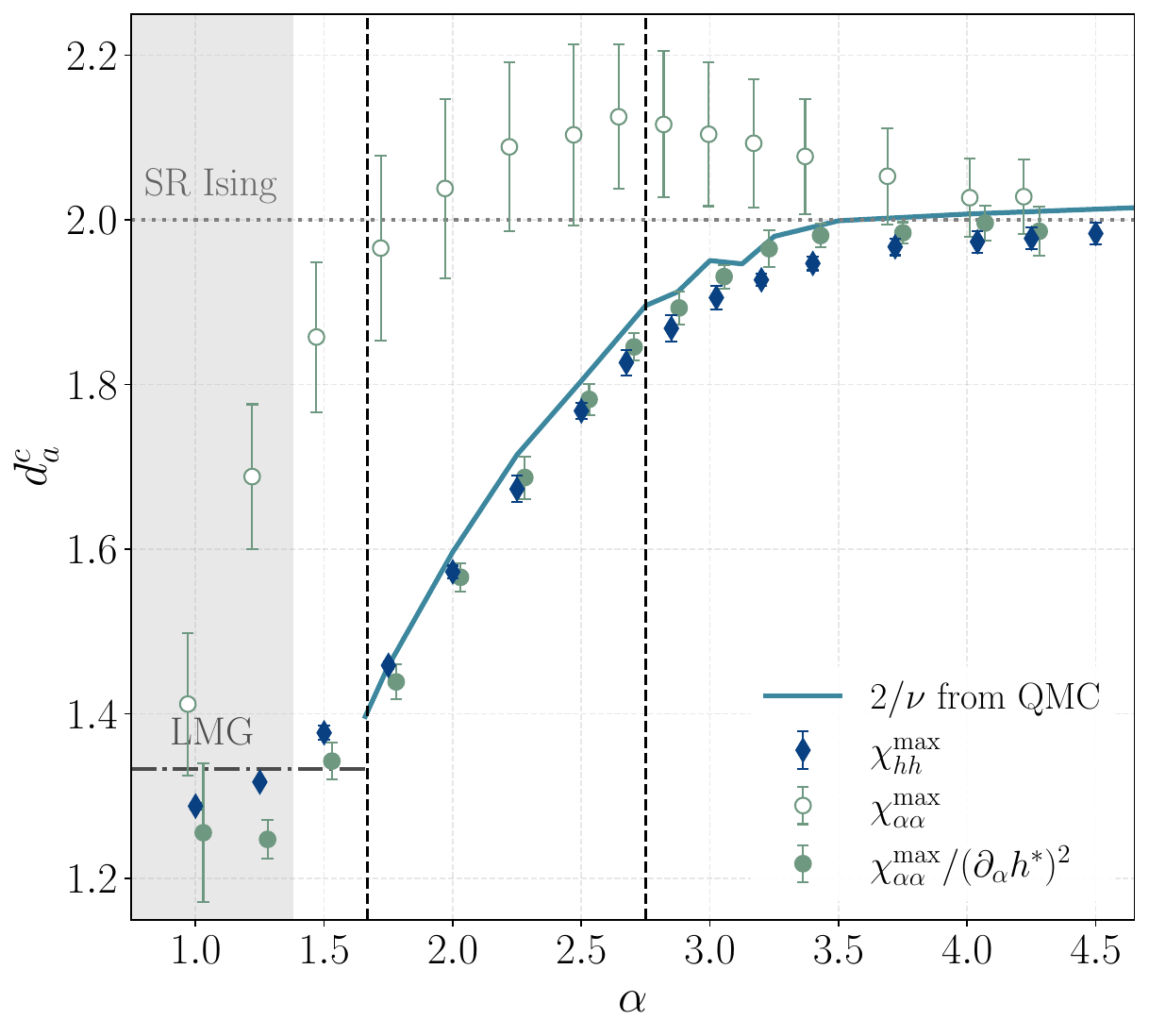}
\caption{Critical adiabatic dimension of the susceptibility peaks, $\chi_{\mu\mu}^{\max}\propto L^{d_a^c(\mu)}$, effective exponents from power-law fits over $L=64-256$: from $\chi_{hh}^{\max}$ (diamonds), from $\chi_{\alpha\alpha}^{\max}$ (open circles) and from $\chi_{\alpha\alpha}^{\max}/(\partial_\alpha h^*)^2$ (filled circles), with $\partial_\alpha h^*$ the slope of the critical line $h_c(\alpha)$ at finite $L$. Solid line: $2/\nu$ with $\nu$ from quantum Monte Carlo~\cite{Koziol2021}, for $\alpha>5/3$. Dash-dotted line: LMG value $4/3$, for $\alpha<5/3$. Dotted line: short-range Ising value $2$. Shaded region: the rank-one relation, Eq.~\eqref{eq:rank1}, is not reached at the accessible sizes and $\chi_{\alpha\alpha}$ is not controlled by the critical line alone (see the discussion below Eq.~\eqref{eq:rank1} and Supplemental Material, Fig.~\ref{fig:S_rank1}(a)). Dashed lines: $\alpha=5/3$ and $\alpha^*=11/4$.}
\label{fig:exponents}
\end{figure}

To extract the scaling, we fit the peak heights over $L=64-256$ as 
\begin{equation}
    \chi_{\mu\mu}^{\max}\propto L^{d_a^c(\mu)},
\end{equation}
where $d_a^c(\mu)$ is the critical adiabatic dimension~\cite{GU_2010}. The results are shown in Fig.~\ref{fig:exponents}.

For $\chi_{hh}$ [Fig.~\ref{fig:exponents}, diamonds], the exponent resolves the three regimes of the phase diagram. In the mean-field regime, $\alpha<5/3$, it stays at $d_a^c(h)\simeq1.3$-$1.4$, close to the LMG value $4/3$, with deviations due to finite-size effects. Here the standard prediction $2/\nu$, with the mean-field $\nu=1/(\alpha-1)$, does not apply: at the mean-field transition the finite-size scaling is the one of the fully connected model, independently of $\alpha$~\cite{Botet1982,Dusuel2004Finite}. 
Above $\alpha=5/3$, the data agree with the QMC curve $2/\nu$~\cite{Koziol2021} at $\alpha=1.75$ and lie slightly below it for $\alpha\geq 2$, before converging at large $\alpha$ to the short-range value~\cite{PhysRevE.87.052131,GU_2010}; in the long-range regime ($5/3<\alpha<\alpha^*$), the effective exponents drift upwards with system size as expected (Supplemental Material, Fig.~\ref{fig:S_rank1}(b)). 
The order-parameter exponent $\beta$, obtained from the collapse of $\langle M_z^2 \rangle$, is similarly consistent with the QMC prediction.
The dynamical exponent $z$ then follows from it through hyperscaling if Sak's value of $\eta$ is assumed (see End Matter, Fig.~\ref{fig:beta_z}).

For $\chi_{\alpha\alpha}$ [Fig.~\ref{fig:exponents}, open circles], the exponent behaves differently: it rises to $d_a^c(\alpha)\approx2.1$ around $\alpha\approx2.7$, well above $d_a^c(h)$, and decreases at larger $\alpha$. This behavior is fixed by the critical line $h_c(\alpha)$. Close to the transition, the ground state depends on the couplings mainly through the distance from the critical line, $h-h_c(\alpha)$. Changing $\alpha$ at fixed $h$ is then equivalent to changing $h$ by $-h_c'(\alpha)\,\delta\alpha$, so that
\begin{equation}\label{eq:rank1}
\chi_{\alpha\alpha}\simeq h_c'(\alpha)^2\,\chi_{hh}
\end{equation}
at the peak~\cite{DiFresco2022}, i.e., the $2\times2$ tensor $\chi_{\mu\eta}$ is of rank one (Supplemental Material, Fig.~\ref{fig:S_det}). 

At finite $L$ the slope $h_c'$ is replaced by the slope $\partial_\alpha h^*$ of the line of the peak positions. 
Dividing it out, $\chi_{\alpha\alpha}^{\max}/(\partial_\alpha h^*)^2$ scales with the same exponent as $\chi_{hh}^{\max}$ for $\alpha\geq3/2$ [Fig.~\ref{fig:exponents}, filled circles].
The larger exponent of $\chi_{\alpha\alpha}^{\max}$ therefore comes from $\partial_\alpha h^*$, which still grows in magnitude with $L$ in the long-range regime, and the exponent decreases towards $d_a^c(h)$ as larger sizes are used (Supplemental Material, Fig.~\ref{fig:S_rank1}). 
We therefore expect $d_a^c(\alpha)=d_a^c(h)$ in the thermodynamic limit.
For $\alpha<3/2$, instead, Eq.~\eqref{eq:rank1} is not reached at the accessible sizes, and $\chi_{\alpha\alpha}$ is not controlled by the critical line alone [shaded region in Fig.~\ref{fig:exponents}].

This result has a direct metrological implication. Since the quantum Fisher information matrix is $F_{\mu\eta}=4\chi_{\mu\eta}$, Eq.~\eqref{eq:rank1} implies that close to the critical line $F_{\mu\eta}\simeq4\chi_{hh}\,v_\mu v_\eta$, with $v=(-h_c'(\alpha),\,1)$ in the $(\alpha,h)$ basis, meaning that at leading order the ground state responds only to changes of the distance from the critical line, $h-h_c(\alpha)$. Each parameter can therefore be estimated with critical precision when the other is known, with single-shot quantum Cram\'er-Rao bounds $\mathrm{Var}(h)\geq1/(4\chi_{hh})$ and $\mathrm{Var}(\alpha)\geq1/(4\chi_{\alpha\alpha})\simeq1/[4h_c'(\alpha)^2\chi_{hh}]$; the latter bound is lowest in the long-range regime, where $\chi_{\alpha\alpha}$ is largest, and grows where the critical line is flat.
If instead $h$ is not known independently and has to be estimated together with $\alpha$, the relevant quantity is the Schur complement $F_{\alpha\alpha}-F_{\alpha h}^2/F_{hh}=4\chi_{\alpha\alpha}(1-\rho^2)$, with $\rho^2=\chi_{\alpha h}^2/(\chi_{\alpha\alpha}\chi_{hh})$, so that $\mathrm{Var}(\alpha)\geq1/[4\chi_{\alpha\alpha}(1-\rho^2)]$; by the rank-one structure, $1-\rho^2$ vanishes at leading order (Supplemental Material, Fig.~\ref{fig:S_det}), and the critical enhancement is lost~\cite{Mihailescu2025}.
Because the ground state of the stoquastic Hamiltonian~\eqref{eq:hamiltonian} is real and positive in the $\sigma^z$ basis, projective $\sigma^z$ measurements saturate these bounds, with classical Fisher information $\mathbb{E}_p[(\partial_\mu\ln p)^2]=4\chi_{\mu\mu}$ ($p=\psi^2$).

\paragraph{Conclusions.}---
We have introduced a conditioned FNQS ansatz~\cite{Rende_2025} to compute the full quantum geometric tensor of the long-range transverse-field Ising chain across its phase diagram $(\alpha, h)$, leveraging its native differentiability with respect to the Hamiltonian parameters. 
This approach gives direct access to both $\chi_{hh}$ and $\chi_{\alpha\alpha}$ across all regimes at a limited cost, opening the way to fidelity-susceptibility studies of nonlocal couplings that reshape the interaction range itself.

We found that, close to the critical line, the two fidelity susceptibilities are not independent probes of the critical behavior of the LR-TFIM: both are controlled by the distance from the critical line. $\chi_{hh}$ follows the expected scaling in the mean-field, long-range and short-range regimes, while $\chi_{\alpha\alpha}$ is non-monotonic in $\alpha$, with an enhancement in the long-range critical regime. We showed that, for $\alpha\gtrsim3/2$, this enhancement is largely due to the slope of the critical line. For $\alpha<3/2$, the non-critical background of $\chi_{\alpha\alpha}$ still causes significant deviations at the accessible system sizes.
From a metrological perspective, the rank-one structure means that the critical sensitivity of the ground state is set by a single quantity, the distance from the critical line. In platforms where $\alpha$ can be tuned, such as trapped-ion simulators, the interaction range can therefore be estimated with a critical enhancement inherited from $\chi_{hh}$ and weighted by the squared slope of the critical line, which is largest in the long-range regime.
Several directions are open for future work. On the methodological side, the combination of FNQS with recently proposed architectures for efficient long-range coupling updates, such as DysonNet~\cite{winter2026dysonnetconstanttimelocalupdates}, could extend the present analysis to two-dimensional long-range models, where the interplay between dimensionality and interaction range remains largely unexplored numerically.
On the physics side, the precise location of the boundary between the long-range and short-range regimes remains an open question. The Sak criterion predicts $\alpha^*=11/4$~\cite{Sak1973}. Close to this boundary, the long-range interaction becomes nearly marginal, leading to slow finite-size corrections that make the crossover difficult to identify numerically, including in quantum Monte Carlo studies~\cite{Koziol2021}. Studying the finite-size scaling of the longitudinal susceptibility at larger system sizes could provide an independent estimate of the crossover point. A separate issue concerns the mean-field regime: for $\alpha<3/2$, the critical contribution to $\chi_{\alpha\alpha}$ is suppressed by the small slope of the critical line, while the non-critical background remains comparable to it at the accessible system sizes. A quantitative estimate of this background would help determine the finite-size corrections to Eq.~\eqref{eq:rank1} in this regime.
Finally, extending the analysis to dynamical quantities, such as the time-dependent fidelity susceptibility after a quench of $\alpha$, could probe the out-of-equilibrium signatures of varying universality classes in experimentally relevant settings.

\paragraph{Acknowledgements.}--- 
Simulations were performed with NetKet~\cite{netket2:2019,vicentini2022netket}. 
This software is built on top of JAX \cite{jax2018github} and Flax \cite{flax2020github}. A.~Santini thanks Andrea Solfanelli for valuable discussions and helpful comments.
G.G. acknowledges the support of the European MSCA Grant 101152898 (DREAMS). A.~Santini acknowledges support by Hi! Paris through the Postdoctoral fellowship, grant HiP-2025-07.
F.V. and A.~Santini acknowledge support by the French Agence Nationale de la Recherche through the NDQM project, grant ANR-23-CE30-0018.
This project was provided with computing HPC and storage resources by GENCI at IDRIS thanks to the grant 2026-A0200515698 on the supercomputer Jean Zay's A100 partition. We acknowledge EuroHPC Joint Undertaking for awarding us access to Leonardo at CINECA, Italy through grant EHPC-AIF-2026SC01-029. This project was made possible thanks to compute and AI resources made available by Mistral.

\paragraph{Data availability.}---  We will make the code used to run
the simulations in this manuscript as well as the data of
the trained models available in a later revision.

\bibliography{bibliography}

@article{PhysRevLett.99.095701,
  title = {Quantum Critical Scaling of the Geometric Tensors},
  author = {Campos Venuti, Lorenzo and Zanardi, Paolo},
  journal = {Phys. Rev. Lett.},
  volume = {99},
  issue = {9},
  pages = {095701},
  numpages = {4},
  year = {2007},
  month = {Aug},
  publisher = {American Physical Society},
  doi = {10.1103/PhysRevLett.99.095701},
  url = {https://link.aps.org/doi/10.1103/PhysRevLett.99.095701}
}

@article{PhysRevB.81.064418,
  title = {Quantum critical scaling of fidelity susceptibility},
  author = {Albuquerque, A. Fabricio and Alet, Fabien and Sire, Cl\'ement and Capponi, Sylvain},
  journal = {Phys. Rev. B},
  volume = {81},
  issue = {6},
  pages = {064418},
  numpages = {12},
  year = {2010},
  month = {Feb},
  publisher = {American Physical Society},
  doi = {10.1103/PhysRevB.81.064418},
  url = {https://link.aps.org/doi/10.1103/PhysRevB.81.064418}
}

@article{RevModPhys.90.035005,
  title = {Quantum metrology with nonclassical states of atomic ensembles},
  author = {Pezz\`e, Luca and Smerzi, Augusto and Oberthaler, Markus K. and Schmied, Roman and Treutlein, Philipp},
  journal = {Rev. Mod. Phys.},
  volume = {90},
  issue = {3},
  pages = {035005},
  numpages = {70},
  year = {2018},
  month = {Sep},
  publisher = {American Physical Society},
  doi = {10.1103/RevModPhys.90.035005},
  url = {https://link.aps.org/doi/10.1103/RevModPhys.90.035005}
}

@article{Rende_2025,
   title={Foundation neural-networks quantum states as a unified {Ansatz} for multiple {Hamiltonians}},
   volume={16},
   ISSN={2041-1723},
   url={http://dx.doi.org/10.1038/s41467-025-62098-x},
   DOI={10.1038/s41467-025-62098-x},
   number={1},
   journal={Nature Communications},
   publisher={Springer Science and Business Media LLC},
   author={Rende, Riccardo and Viteritti, Luciano Loris and Becca, Federico and Scardicchio, Antonello and Laio, Alessandro and Carleo, Giuseppe},
   year={2025},
   month=aug,
   pages={7213} }

@inproceedings{vaswani2017attention,
  title={Attention is all you need},
  author={Vaswani, Ashish and Shazeer, Noam and Parmar, Niki and Uszkoreit, Jakob and Jones, Llion and Gomez, Aidan N and Kaiser, {\L}ukasz and Polosukhin, Illia},
  booktitle={Advances in Neural Information Processing Systems},
  volume={30},
  pages={5998--6008},
  year={2017}
}

@article{Viteritti_2023,
   title={Transformer Variational Wave Functions for Frustrated Quantum Spin Systems},
   volume={130},
   ISSN={1079-7114},
   url={http://dx.doi.org/10.1103/PhysRevLett.130.236401},
   DOI={10.1103/physrevlett.130.236401},
   number={23},
   journal={Physical Review Letters},
   publisher={American Physical Society (APS)},
   author={Viteritti, Luciano Loris and Rende, Riccardo and Becca, Federico},
   year={2023},
   month=jun }

@article{
doi:10.1073/pnas.2605010123,
author = {Luciano Loris Viteritti  and Riccardo Rende  and Giacomo Bracci Testasecca  and Jacopo Niedda  and Roderich Moessner  and Giuseppe Carleo  and Antonello Scardicchio },
title = {Quantum spin glass in the two-dimensional disordered Heisenberg model via foundation neural-network quantum states},
journal = {Proceedings of the National Academy of Sciences},
volume = {123},
number = {49},
pages = {e2605010123},
year = {2026},
doi = {10.1073/pnas.2605010123},
URL = {https://www.pnas.org/doi/abs/10.1073/pnas.2605010123},
eprint = {https://www.pnas.org/doi/pdf/10.1073/pnas.2605010123}}

@article{t72h-tkcx,
  title = {Neural wave functions for high-pressure atomic hydrogen},
  author = {Linteau, David and Moroni, Saverio and Carleo, Giuseppe and Holzmann, Markus},
  journal = {Phys. Rev. Res.},
  volume = {8},
  issue = {2},
  pages = {L022007},
  numpages = {9},
  year = {2026},
  month = {Apr},
  publisher = {American Physical Society},
  doi = {10.1103/t72h-tkcx},
  url = {https://link.aps.org/doi/10.1103/t72h-tkcx}
}

@article{Monroe2021,
  author  = {C. Monroe and W. C. Campbell and L.-M. Duan and Z.-X. Gong and A. V. Gorshkov and P. W. Hess and R. Islam and K. Kim and N. M. Linke and G. Pagano and P. Richerme and C. Senko and N. Y. Yao},
  title   = {Programmable quantum simulations of spin systems with trapped ions},
  journal = {Rev. Mod. Phys.},
  volume  = {93},
  pages   = {025001},
  year    = {2021},
  doi     = {10.1103/RevModPhys.93.025001}
}

@article{Browaeys2020,
  author  = {A. Browaeys and T. Lahaye},
  title   = {Many-body physics with individually controlled {Rydberg} atoms},
  journal = {Nat. Phys.},
  volume  = {16},
  pages   = {132--142},
  year    = {2020},
  doi     = {10.1038/s41567-019-0733-z}
}

@article{Yan2013,
  author  = {B. Yan and S. A. Moses and B. Gadway and J. P. Covey and K. R. A. Hazzard and A. M. Rey and D. S. Jin and J. Ye},
  title   = {Observation of dipolar spin-exchange interactions with lattice-confined polar molecules},
  journal = {Nature},
  volume  = {501},
  pages   = {521--525},
  year    = {2013},
  doi     = {10.1038/nature12483}
}

@article{Ritsch2013,
  author  = {H. Ritsch and P. Domokos and F. Brennecke and T. Esslinger},
  title   = {Cold atoms in cavity-generated dynamical optical potentials},
  journal = {Rev. Mod. Phys.},
  volume  = {85},
  pages   = {553--601},
  year    = {2013},
  doi     = {10.1103/RevModPhys.85.553}
}

@article{Sak1973,
  author  = {J. Sak},
  title   = {Recursion Relations and Fixed Points for Ferromagnets with Long-Range Interactions},
  journal = {Phys. Rev. B},
  volume  = {8},
  pages   = {281--285},
  year    = {1973},
  doi     = {10.1103/PhysRevB.8.281}
}

@article{Defenu2015,
  author  = {N. Defenu and A. Trombettoni and A. Codello},
  title   = {Fixed-point structure and effective fractional dimensionality for {O(N)} models with long-range interactions},
  journal = {Phys. Rev. E},
  volume  = {92},
  pages   = {052113},
  year    = {2015},
  doi     = {10.1103/PhysRevE.92.052113}
}

@book{campa2014physics,
	author = {Campa, A and Dauxois, Thierry and Fanelli, D and Ruffo, S},
	publisher = {Oxford Univ. Press},
	title = {{Physics of Long-Range Interacting Systems}},
	year = {2014}}

@book{Becca_Sorella_2017, place={Cambridge}, title={Quantum Monte Carlo Approaches for Correlated Systems}, publisher={Cambridge University Press}, author={Becca, Federico and Sorella, Sandro}, year={2017}}

@article{defenu2021longrange,
   title = {Long-range interacting quantum systems},
  author = {Defenu, Nicol\`o and Donner, Tobias and Macr\`{\i}, Tommaso and Pagano, Guido and Ruffo, Stefano and Trombettoni, Andrea},
  journal = {Rev. Mod. Phys.},
  volume = {95},
  issue = {3},
  pages = {035002},
  numpages = {70},
  year = {2023},
  month = {Aug},
  publisher = {American Physical Society},
  doi = {10.1103/RevModPhys.95.035002},
  url = {https://link.aps.org/doi/10.1103/RevModPhys.95.035002}
}

@article{defenu2021metastability,
  title={Metastability and discrete spectrum of long-range systems},
  author={Defenu, Nicol{\`o}},
  journal={Proceedings of the National Academy of Sciences},
  volume={118},
  number={30},
  pages={e2101785118},
  year={2021},
  publisher={National Academy of Sciences}
}

@article{tran2020hierarchy,
  title={Hierarchy of linear light cones with long-range interactions},
  author={Tran, Minh C. and Chen, Chi-Fang and Ehrenberg, Adam and Guo, Andrew Y. and Deshpande, Abhinav and Hong, Yifan and Gong, Zhe-Xuan and Gorshkov, Alexey V. and Lucas, Andrew},
  journal={Physical Review X},
  volume={10},
  number={3},
  pages={031009},
  year={2020},
  publisher={American Physical Society},
  doi={10.1103/PhysRevX.10.031009}
}

@article{chen2019finite,
  title={Finite speed of quantum scrambling with long range interactions},
  author={Chen, Chi-Fang and Lucas, Andrew},
  journal={Physical Review Letters},
  volume={123},
  number={25},
  pages={250605},
  year={2019},
  publisher={American Physical Society},
  doi={10.1103/PhysRevLett.123.250605}
}

@article{regemortel2016information,
  title={Information propagation and equilibration in long-range {Kitaev} chains},
  author={Van Regemortel, Mathias and Sels, Dries and Wouters, Michiel},
  journal={Physical Review A},
  volume={93},
  number={3},
  pages={032311},
  year={2016},
  publisher={American Physical Society},
  doi={10.1103/PhysRevA.93.032311}
}

@article{russomanno2017floquet,
  title={Floquet time crystal in the Lipkin-Meshkov-Glick model},
  author={Russomanno, Angelo and Iemini, Fernando and Dalmonte, Marcello and Fazio, Rosario},
  journal={Physical Review B},
  volume={95},
  number={21},
  pages={214307},
  year={2017},
  publisher={APS}
}

@article{pizzi2021higher,
  title={Higher-order and fractional discrete time crystals in clean long-range interacting systems},
  author={Pizzi, Andrea and Knolle, Johannes and Nunnenkamp, Andreas},
  journal={Nature communications},
  volume={12},
  number={1},
  pages={2341},
  year={2021},
  publisher={Nature Publishing Group UK London}
}

@article{HAFFNER2008155,
title = {Quantum computing with trapped ions},
journal = {Physics Reports},
volume = {469},
number = {4},
pages = {155-203},
year = {2008},
issn = {0370-1573},
doi = {10.1016/j.physrep.2008.09.003},
url = {https://www.sciencedirect.com/science/article/pii/S0370157308003463},
author = {H. Häffner and C.F. Roos and R. Blatt}
}

@article{lahaye2009physics,
	doi = {10.1088/0034-4885/72/12/126401},
	url = {https://doi.org/10.1088/0034-4885/72/12/126401},
	year = 2009,
	month = {11},
	publisher = {{IOP} Publishing},
	volume = {72},
	number = {12},
	pages = {126401},
	author = {T Lahaye and C Menotti and L Santos and M Lewenstein and T Pfau},
	title = {The physics of dipolar bosonic quantum gases},
	journal = {Rep. Prog. Phys.}
}

@article{saffman2010quantum,
  title = {Quantum information with Rydberg atoms},
  author = {Saffman, M. and Walker, T. G. and M\o{}lmer, K.},
  journal = {Rev. Mod. Phys.},
  volume = {82},
  issue = {3},
  pages = {2313--2363},
  numpages = {0},
  year = {2010},
  month = {8},
  publisher = {American Physical Society},
  doi = {10.1103/RevModPhys.82.2313},
  url = {https://link.aps.org/doi/10.1103/RevModPhys.82.2313}
}

@ARTICLE{bernien2017quantum,
       author = {{Bernien}, Hannes and {Schwartz}, Sylvain and {Keesling}, Alexander and {Levine}, Harry and {Omran}, Ahmed and {Pichler}, Hannes and {Choi}, Soonwon and {Zibrov}, Alexander S. and {Endres}, Manuel and {Greiner}, Markus and {Vuleti{\'c}}, Vladan and {Lukin}, Mikhail D.},
        title = "{Probing many-body dynamics on a 51-atom quantum simulator}",
      journal = {Nature},
         year = 2017,
        month = {11},
       volume = {551},
       number = {7682},
        pages = {579-584},
          doi = {10.1038/nature24622}
}

@article{mivehvar2021cavity,
   title={Cavity {QED} with quantum gases: new paradigms in many-body physics},
   volume={70},
   ISSN={1460-6976},
   url={http://dx.doi.org/10.1080/00018732.2021.1969727},
   DOI={10.1080/00018732.2021.1969727},
   number={1},
   journal={Adv. Phys.},
   publisher={Informa UK Limited},
   author={Mivehvar, Farokh and Piazza, Francesco and Donner, Tobias and Ritsch, Helmut},
   year={2021},
   month={1},
   pages={1–153}
}

@article{kastner2011diverging,
  title = {Diverging Equilibration Times in Long-Range Quantum Spin Models},
  author = {Kastner, Michael},
  journal = {Phys. Rev. Lett.},
  volume = {106},
  issue = {13},
  pages = {130601},
  numpages = {4},
  year = {2011},
  month = {Mar},
  publisher = {American Physical Society},
  doi = {10.1103/PhysRevLett.106.130601},
  url = {https://link.aps.org/doi/10.1103/PhysRevLett.106.130601}
}

@article{pappalardi2018scrambling,
  title = {Scrambling and entanglement spreading in long-range spin chains},
  author = {Pappalardi, Silvia and Russomanno, Angelo and \ifmmode \check{Z}\else \v{Z}\fi{}unkovi\ifmmode \check{c}\else \v{c}\fi{}, Bojan and Iemini, Fernando and Silva, Alessandro and Fazio, Rosario},
  journal = {Phys. Rev. B},
  volume = {98},
  issue = {13},
  pages = {134303},
  numpages = {11},
  year = {2018},
  month = {Oct},
  publisher = {American Physical Society},
  doi = {10.1103/PhysRevB.98.134303},
  url = {https://link.aps.org/doi/10.1103/PhysRevB.98.134303}
}

@article{giachetti2023entanglement,
  title={Entanglement propagation and dynamics in non-additive quantum systems},
  author={Giachetti, Guido and Defenu, Nicol{\`o}},
  journal={Scientific Reports},
  volume={13},
  number={1},
  pages={12388},
  year={2023},
  publisher={Nature Publishing Group UK London}
}

@article{giachetti2023fractal,
  title={Fractal nature of high-order time crystal phases},
  author={Giachetti, Guido and Solfanelli, Andrea and Correale, Lorenzo and Defenu, Nicol{\`o}},
  journal={Physical Review B},
  volume={108},
  number={14},
  pages={L140102},
  year={2023},
  publisher={APS}
}

@article{lerose2020origin,
  title = {Origin of the slow growth of entanglement entropy in long-range interacting spin systems},
  author = {Lerose, Alessio and Pappalardi, Silvia},
  journal = {Phys. Rev. Res.},
  volume = {2},
  issue = {1},
  pages = {012041(R)},
  numpages = {7},
  year = {2020},
  month = {Feb},
  publisher = {American Physical Society},
  doi = {10.1103/PhysRevResearch.2.012041},
  url = {https://link.aps.org/doi/10.1103/PhysRevResearch.2.012041}
}

@article{PhysRevE.78.032103,
  title = {Quantum criticality of the Lipkin-Meshkov-Glick model in terms of fidelity susceptibility},
  author = {Kwok, Ho-Man and Ning, Wen-Qiang and Gu, Shi-Jian and Lin, Hai-Qing},
  journal = {Phys. Rev. E},
  volume = {78},
  issue = {3},
  pages = {032103},
  numpages = {4},
  year = {2008},
  month = {Sep},
  publisher = {American Physical Society},
  doi = {10.1103/PhysRevE.78.032103},
  url = {https://link.aps.org/doi/10.1103/PhysRevE.78.032103}
}

@article{giachetti2021EPL,
	author = {Giachetti, Guido and Defenu, N and Ruffo, Stefano and Trombettoni, Andrea},
	title = {Self-consistent harmonic approximation in presence of non-local couplings},
	DOI= "10.1209/0295-5075/133/57004",
	url= "https://doi.org/10.1209/0295-5075/133/57004",
	journal = {EPL},
	year = 2021,
	month ={4},
	volume = 133,
	number = 5,
	pages = "57004",
}

@article{giachetti2021prl,
  title = {{B}erezinskii-{K}osterlitz-{T}houless Phase Transitions with Long-Range Couplings},
  author = {Giachetti, Guido and Defenu, Nicol\`o and Ruffo, Stefano and Trombettoni, Andrea},
  journal = {Phys. Rev. Lett.},
  volume = {127},
  pages = {156801},
  numpages = {7},
  year = {2021},
  month = {10},
  publisher = {American Physical Society},
  doi = {10.1103/PhysRevLett.127.156801},
  url = {https://link.aps.org/doi/10.1103/PhysRevLett.127.156801}
}

@article{giachetti2022prb,
  title = {{B}erezinskii-{K}osterlitz-{T}houless transitions in classical and quantum long-range systems},
  author = {Giachetti, Guido and Trombettoni, Andrea and Ruffo, Stefano and Defenu, Nicol\`o},
  journal = {Phys. Rev. B},
  volume = {106},
  issue = {1},
  pages = {014106},
  numpages = {15},
  year = {2022},
  month = {7},
  publisher = {American Physical Society},
  doi = {10.1103/PhysRevB.106.014106},
  url = {https://link.aps.org/doi/10.1103/PhysRevB.106.014106}
}

@article{giachetti2023villain,
  title={{Villain model with long-range couplings}},
  author={Giachetti, Guido and Defenu, Nicol{\`o} and Ruffo, Stefano and Trombettoni, Andrea},
  journal={Journal of High Energy Physics},
  volume={2023},
  number={2},
  pages={238},
  year={2023},
  publisher={Springer},
  doi={10.1007/JHEP02(2023)238}
}

@article{walther2026persistence,
  title = {Persistence of the Berezinskii-Kosterlitz-Thouless Transition with Long-Range Couplings},
  author = {Walther, Luis and Willsher, Josef and Knolle, Johannes},
  journal = {Phys. Rev. Lett.},
  volume = {136},
  issue = {22},
  pages = {227102},
  numpages = {9},
  year = {2026},
  month = {Jun},
  publisher = {American Physical Society},
  doi = {10.1103/9y2v-ybdb},
  url = {https://link.aps.org/doi/10.1103/9y2v-ybdb}
}

@article{xiao2025two,
  title={Two-dimensional XY ferromagnet induced by long-range interaction},
  author={Xiao, Tianning and Yao, Dingyun and Zhang, Chao and Fan, Zhijie and Deng, Youjin},
  journal={Chinese Physics Letters},
  volume={42},
  number={7},
  pages={070002},
  year={2025},
  publisher={Chinese Physical Society and IOP Publishing Ltd}
}

@article{DiFresco2022,
  title = {Multiparameter quantum critical metrology},
  author = {Di Fresco, Giovanni and Spagnolo, Bernardo and Valenti, Davide and Carollo, Angelo},
  journal = {SciPost Phys.},
  volume = {13},
  pages = {077},
  year = {2022},
  doi = {10.21468/SciPostPhys.13.4.077}
}

@article{Mihailescu2025,
  title = {Uncertain quantum critical metrology: From single- to multiparameter sensing},
  author = {Mihailescu, George and Campbell, Steve and Gietka, Karol},
  journal = {Phys. Rev. A},
  volume = {111},
  issue = {5},
  pages = {052621},
  year = {2025},
  doi = {10.1103/PhysRevA.111.052621}
}

@misc{Li2026renormalization,
      title={Perturbative Renormalization and Universality Diagram for Long-Range Quantum Criticality}, 
      author={Zhiyi Li and Zhijie Fan and Kun Chen and Youjin Deng},
      year={2026},
      eprint={2606.22407},
      archivePrefix={arXiv},
      primaryClass={cond-mat.stat-mech},
      url={https://arxiv.org/abs/2606.22407}, 
}

@article{yao2025nonclassical,
  title={Nonclassical regime of the two-dimensional long-range XY model: A comprehensive Monte Carlo study},
  author={Yao, Dingyun and Xiao, Tianning and Zhang, Chao and Deng, Youjin and Fan, Zhijie},
  journal={Physical Review B},
  volume={112},
  number={14},
  pages={144429},
  year={2025},
  publisher={APS}
}

@article{maghrebi2017continuous,
  title={Continuous symmetry breaking in 1d long-range interacting quantum systems},
  author={Maghrebi, Mohammad F and Gong, Zhe-Xuan and Gorshkov, Alexey V},
  journal={Physical review letters},
  volume={119},
  number={2},
  pages={023001},
  year={2017},
  publisher={APS}
}

@article{PhysRevE.87.052131,
  title = {Fidelity susceptibility of the quantum Ising model in a transverse field: The exact solution},
  author = {Damski, Bogdan},
  journal = {Phys. Rev. E},
  volume = {87},
  issue = {5},
  pages = {052131},
  numpages = {6},
  year = {2013},
  month = {May},
  publisher = {American Physical Society},
  doi = {10.1103/PhysRevE.87.052131},
  url = {https://link.aps.org/doi/10.1103/PhysRevE.87.052131}
}

@article{Zhu_2018,
   title={Fidelity and criticality of a quantum Ising chain with long-range interactions},
   volume={98},
   ISSN={2469-9934},
   url={http://dx.doi.org/10.1103/PhysRevA.98.023607},
   DOI={10.1103/physreva.98.023607},
   number={2},
   journal={Physical Review A},
   publisher={American Physical Society (APS)},
   author={Zhu, Zhangqi and Sun, Gaoyong and You, Wen-Long and Shi, Da-Ning},
   year={2018},
   month=aug }

@article{Defenu2017,
  title = {Criticality and phase diagram of quantum long-range O($N$) models},
  author = {Defenu, Nicol\`o and Trombettoni, Andrea and Ruffo, Stefano},
  journal = {Phys. Rev. B},
  volume = {96},
  issue = {10},
  pages = {104432},
  numpages = {11},
  year = {2017},
  month = {Sep},
  publisher = {American Physical Society},
  doi = {10.1103/PhysRevB.96.104432},
  url = {https://link.aps.org/doi/10.1103/PhysRevB.96.104432}
}

@article{GU_2010,
   title={FIDELITY APPROACH TO QUANTUM PHASE TRANSITIONS},
   volume={24},
   ISSN={1793-6578},
   url={http://dx.doi.org/10.1142/S0217979210056335},
   DOI={10.1142/s0217979210056335},
   number={23},
   journal={International Journal of Modern Physics B},
   publisher={World Scientific Pub Co Pte Ltd},
   author={GU, SHI-JIAN},
   year={2010},
   month=sep, pages={4371–4458} }

@article{kac1969critical,
  title={Critical behavior of several lattice models with long-range interaction},
  author={Kac, Mark and Thompson, Colin J},
  journal={Journal of mathematical physics},
  volume={10},
  number={8},
  pages={1373--1386},
  year={1969},
  publisher={American Institute of Physics}
}

@article{Dyson1969,
author={Dyson, Freeman J.},
title={Existence of a phase-transition in a one-dimensional Ising ferromagnet},
journal={Comm. Math. Phys.},
year={1969},
month={6},
day={01},
volume={12},
number={2},
pages={91-107},
issn={1432-0916},
doi={10.1007/BF01645907},
url={https://doi.org/10.1007/BF01645907}
}

@article{Thouless1969,
  title = {Long-Range Order in One-Dimensional Ising Systems},
  author = {Thouless, D. J.},
  journal = {Phys. Rev.},
  volume = {187},
  issue = {2},
  pages = {732--733},
  numpages = {0},
  year = {1969},
  month = {11},
  publisher = {American Physical Society},
  doi = {10.1103/PhysRev.187.732},
  url = {https://link.aps.org/doi/10.1103/PhysRev.187.732}
}

@article{anderson1969exact,
  title = {Exact Results in the Kondo Problem: Equivalence to a Classical One-Dimensional Coulomb Gas},
  author = {Anderson, P. W. and Yuval, G.},
  journal = {Phys. Rev. Lett.},
  volume = {23},
  issue = {2},
  pages = {89--92},
  numpages = {0},
  year = {1969},
  month = {7},
  publisher = {American Physical Society},
  doi = {10.1103/PhysRevLett.23.89},
  url = {https://link.aps.org/doi/10.1103/PhysRevLett.23.89}
}

@article{cardy1981one,
	doi = {10.1088/0305-4470/14/6/017},
	url = {https://doi.org/10.1088/0305-4470/14/6/017},
	year = 1981,
	month = {6},
	publisher = {{IOP} Publishing},
	volume = {14},
	number = {6},
	pages = {1407--1415},
	author = {J L Cardy},
	title = {One-dimensional models with $1/r^{2}$ interactions},
	journal = {J. Phys. A}
}

@article{Kosterlitz76,
  title = {Phase Transitions in Long-Range Ferromagnetic Chains},
  author = {Kosterlitz, J. M.},
  journal = {Phys. Rev. Lett.},
  volume = {37},
  issue = {23},
  pages = {1577--1580},
  numpages = {0},
  year = {1976},
  month = {12},
  publisher = {American Physical Society},
  doi = {10.1103/PhysRevLett.37.1577},
  url = {https://link.aps.org/doi/10.1103/PhysRevLett.37.1577}
}

@article{pagni2026one,
  title={One-dimensional long-range Ising model: Two almost equivalent approximations},
  author={Pagni, Valerio and Giachetti, Guido and Trombettoni, Andrea and Defenu, Nicol{\`o}},
  journal={Physical Review B},
  volume={113},
  number={1},
  pages={014406},
  year={2026},
  publisher={APS}
}

@article{defenu2024out,
  title={Out-of-equilibrium dynamics of quantum many-body systems with long-range interactions},
  author={Defenu, Nicol{\`o} and Lerose, Alessio and Pappalardi, Silvia},
  journal={Physics Reports},
  volume={1074},
  pages={1--92},
  year={2024},
  publisher={Elsevier}
}

@misc{winter2026dysonnetconstanttimelocalupdates,
      title={DysonNet: Constant-Time Local Updates for Neural Quantum States}, 
      author={Lucas Winter and Andreas Nunnenkamp},
      year={2026},
      eprint={2603.11189},
      archivePrefix={arXiv},
      primaryClass={quant-ph},
      url={https://arxiv.org/abs/2603.11189}, 
}

@article{Wu_2024,
   title={Variational benchmarks for quantum many-body problems},
   volume={386},
   ISSN={1095-9203},
   url={http://dx.doi.org/10.1126/science.adg9774},
   DOI={10.1126/science.adg9774},
   number={6719},
   journal={Science},
   publisher={American Association for the Advancement of Science (AAAS)},
   author={Wu, Dian and Rossi, Riccardo and Vicentini, Filippo and Astrakhantsev, Nikita and Becca, Federico and Cao, Xiaodong and Carrasquilla, Juan and Ferrari, Francesco and Georges, Antoine and Hibat-Allah, Mohamed and Imada, Masatoshi and Läuchli, Andreas M. and Mazzola, Guglielmo and Mezzacapo, Antonio and Millis, Andrew and Robledo Moreno, Javier and Neupert, Titus and Nomura, Yusuke and Nys, Jannes and Parcollet, Olivier and Pohle, Rico and Romero, Imelda and Schmid, Michael and Silvester, J. Maxwell and Sorella, Sandro and Tocchio, Luca F. and Wang, Lei and White, Steven R. and Wietek, Alexander and Yang, Qi and Yang, Yiqi and Zhang, Shiwei and Carleo, Giuseppe},
   year={2024},
   month=oct, pages={296–301} 
   }

@article{lipkin1965validity,
  title={Validity of many-body approximation methods for a solvable model:(I). Exact solutions and perturbation theory},
  author={Lipkin, Harry J and Meshkov, N and Glick, AJ},
  journal={Nuclear Physics},
  volume={62},
  number={2},
  pages={188--198},
  year={1965},
  publisher={Elsevier}
}

@article{RoscildeQCMetrology,
  title = {Quantum Critical Metrology},
  author = {Fr\'erot, Ir\'en\'ee and Roscilde, Tommaso},
  journal = {Phys. Rev. Lett.},
  volume = {121},
  issue = {2},
  pages = {020402},
  numpages = {6},
  year = {2018},
  month = {Jul},
  publisher = {American Physical Society},
  doi = {10.1103/PhysRevLett.121.020402},
  url = {https://link.aps.org/doi/10.1103/PhysRevLett.121.020402}
}

@article{RoscildeQCQuantumCorrelation,
	author = {Fr{\'e}rot, Ir{\'e}n{\'e}e and Roscilde, Tommaso},
	date = {2019/02/04},
	doi = {10.1038/s41467-019-08324-9},
	id = {Fr{\'e}rot2019},
	isbn = {2041-1723},
	journal = {Nature Communications},
	number = {1},
	pages = {577},
	title = {Reconstructing the quantum critical fan of strongly correlated systems using quantum correlations},
	url = {https://doi.org/10.1038/s41467-019-08324-9},
	volume = {10},
	year = {2019}
}

@article{PhysRevLett.72.3439,
  title = {Statistical distance and the geometry of quantum states},
  author = {Braunstein, Samuel L. and Caves, Carlton M.},
  journal = {Phys. Rev. Lett.},
  volume = {72},
  issue = {22},
  pages = {3439--3443},
  numpages = {0},
  year = {1994},
  month = {May},
  publisher = {American Physical Society},
  doi = {10.1103/PhysRevLett.72.3439},
  url = {https://link.aps.org/doi/10.1103/PhysRevLett.72.3439}
}

@article{nphys1958,
	author = {Escher, B. M. and de Matos Filho, R. L. and Davidovich, L.},
	date = {2011/05/01},
	doi = {10.1038/nphys1958},
	id = {Escher2011},
	isbn = {1745-2481},
	journal = {Nature Physics},
	number = {5},
	pages = {406--411},
	title = {General framework for estimating the ultimate precision limit in noisy quantum-enhanced metrology},
	url = {https://doi.org/10.1038/nphys1958},
	volume = {7},
	year = {2011}
    }

@article{multipartiteEntanglement_1,
  title = {Fisher information and multiparticle entanglement},
  author = {Hyllus, Philipp and Laskowski, Wies\l{}aw and Krischek, Roland and Schwemmer, Christian and Wieczorek, Witlef and Weinfurter, Harald and Pezz\'e, Luca and Smerzi, Augusto},
  journal = {Phys. Rev. A},
  volume = {85},
  issue = {2},
  pages = {022321},
  numpages = {10},
  year = {2012},
  month = {Feb},
  publisher = {American Physical Society},
  doi = {10.1103/PhysRevA.85.022321},
  url = {https://link.aps.org/doi/10.1103/PhysRevA.85.022321}
}

@article{multipartiteEntanglement_2,
  title = {Multipartite entanglement and high-precision metrology},
  author = {T\'oth, G\'eza},
  journal = {Phys. Rev. A},
  volume = {85},
  issue = {2},
  pages = {022322},
  numpages = {8},
  year = {2012},
  month = {Feb},
  publisher = {American Physical Society},
  doi = {10.1103/PhysRevA.85.022322},
  url = {https://link.aps.org/doi/10.1103/PhysRevA.85.022322}
}

@article{Zunkovic2018Dynamical,
  author  = {{\v Z}unkovi{\v c}, Bojan and Heyl, Markus and Knap, Michael
             and Silva, Alessandro},
  title   = {Dynamical Quantum Phase Transitions in Spin Chains with Long-Range Interactions: Merging Different Concepts of Nonequilibrium Criticality},
  journal = {Physical Review Letters},
  volume  = {120},
  number  = {13},
  pages   = {130601},
  year    = {2018},
  doi     = {10.1103/PhysRevLett.120.130601}
  }

@article{Fisher1972Critical,
  author  = {Fisher, Michael E. and Ma, Shang-keng and Nickel, B. G.},
  title   = {Critical Exponents for Long-Range Interactions},
  journal = {Physical Review Letters},
  volume  = {29},
  number  = {14},
  pages   = {917--920},
  year    = {1972},
  doi     = {10.1103/PhysRevLett.29.917}
}

@article{Koffel2012Entanglement,
  author  = {Koffel, Thomas and Lewenstein, Maciej and Tagliacozzo, Luca},
  title   = {Entanglement Entropy for the Long-Range Ising Chain in a Transverse Field},
  journal = {Physical Review Letters},
  volume  = {109},
  number  = {26},
  pages   = {267203},
  year    = {2012},
  doi     = {10.1103/PhysRevLett.109.267203}
}

@article{gherardini2024universal,
  title={Universal defects statistics with strong long-range interactions},
  author={Gherardini, Stefano and Buffoni, Lorenzo and Defenu, Nicol{\`o}},
  journal={Physical Review Letters},
  volume={133},
  number={11},
  pages={113401},
  year={2024},
  publisher={APS}
}

@article{De2025Nonequilibrium,
  author  = {De, Arinjoy and Cook, Patrick and Ali, Mostafa and Collins, Kate
             and Morong, William and Paz, Daniel and Titum, Paraj and Pagano, Guido
             and Gorshkov, Alexey V. and Maghrebi, Mohammad and Monroe, Christopher},
  title   = {Non-equilibrium critical scaling and universality in a quantum simulator},
  journal = {Nature Communications},
  volume  = {16},
  pages   = {7939},
  year    = {2025},
  doi     = {10.1038/s41467-025-63398-y}
}

@article{Puebla2019Quantum,
  author  = {Puebla, Ricardo and Marty, Oliver and Plenio, Martin B.},
  title   = {Quantum Kibble-Zurek physics in long-range transverse-field Ising models},
  journal = {Physical Review A},
  volume  = {100},
  number  = {3},
  pages   = {032115},
  year    = {2019},
  doi     = {10.1103/PhysRevA.100.032115}
}

@article{Lieb1961Two,
  author  = {Lieb, Elliott and Schultz, Theodore and Mattis, Daniel},
  title   = {Two Soluble Models of an Antiferromagnetic Chain},
  journal = {Annals of Physics},
  volume  = {16},
  number  = {3},
  pages   = {407--466},
  year    = {1961},
  doi     = {10.1016/0003-4916(61)90115-4}
}

@article{Pfeuty1970One,
  author  = {Pfeuty, Pierre},
  title   = {The One-Dimensional Ising Model with a Transverse Field},
  journal = {Annals of Physics},
  volume  = {57},
  number  = {1},
  pages   = {79--90},
  year    = {1970},
  doi     = {10.1016/0003-4916(70)90270-8}
}

@article{Meshkov1965Validity,
  author  = {Meshkov, N. and Glick, A. J. and Lipkin, H. J.},
  title   = {Validity of Many-Body Approximation Methods for a Solvable Model: (II). Linearization Procedures},
  journal = {Nuclear Physics},
  volume  = {62},
  number  = {2},
  pages   = {199--210},
  year    = {1965},
  doi     = {10.1016/0029-5582(65)90863-1}
}

@article{Dusuel2004Finite,
  author  = {Dusuel, S{\'e}bastien and Vidal, Julien},
  title   = {Finite-Size Scaling Exponents of the Lipkin-Meshkov-Glick Model},
  journal = {Physical Review Letters},
  volume  = {93},
  number  = {23},
  pages   = {237204},
  year    = {2004},
  doi     = {10.1103/PhysRevLett.93.237204}
}

@article{muller2022measurement,
  title={Measurement-induced dark state phase transitions in long-ranged fermion systems},
  author={M{\"u}ller, Thomas and Diehl, Sebastian and Buchhold, Michael},
  journal={Physical Review Letters},
  volume={128},
  number={1},
  pages={010605},
  year={2022},
  publisher={APS}
}

@article{giachetti2023elusive,
  title={Elusive phase transition in the replica limit of monitored systems},
  author={Giachetti, Guido and De Luca, Andrea},
  journal={arXiv preprint arXiv:2306.12166},
  year={2023}
}

@article{delmonte2025measurement,
  title={Measurement-induced phase transitions in monitored infinite-range interacting systems},
  author={Delmonte, Anna and Li, Zejian and Passarelli, Gianluca and Song, Eric Yilun and Barberena, Diego and Rey, Ana Maria and Fazio, Rosario},
  journal={Physical Review Research},
  volume={7},
  number={2},
  pages={023082},
  year={2025},
  publisher={APS}
}

@article{Benedetti2025one,
  title = {One-Dimensional Ising Model with $1/{r}^{1.99}$ Interaction},
  author = {Benedetti, Dario and Lauria, Edoardo and Maz\'a\ifmmode \check{c}\else \v{c}\fi{}, Dalimil and van Vliet, Philine},
  journal = {Phys. Rev. Lett.},
  volume = {134},
  issue = {20},
  pages = {201602},
  numpages = {8},
  year = {2025},
  month = {May},
  publisher = {American Physical Society},
  doi = {10.1103/PhysRevLett.134.201602},
  url = {https://link.aps.org/doi/10.1103/PhysRevLett.134.201602}
}

@article{Behan2017,
  title = {Long-Range Critical Exponents near the Short-Range Crossover},
  author = {Behan, Connor and Rastelli, Leonardo and Rychkov, Slava and Zan, Bernardo},
  journal = {Phys. Rev. Lett.},
  volume = {118},
  issue = {24},
  pages = {241601},
  numpages = {5},
  year = {2017},
  month = {Jun},
  publisher = {American Physical Society},
  doi = {10.1103/PhysRevLett.118.241601},
  url = {https://link.aps.org/doi/10.1103/PhysRevLett.118.241601}
}

@inproceedings{peebles2023scalable,
  title={Scalable Diffusion Models with Transformers},
  author={Peebles, William and Xie, Saining},
  booktitle={Proceedings of the IEEE/CVF International Conference on Computer Vision (ICCV)},
  pages={4195--4205},
  year={2023}
}

@article{chen2024empowering,
  title={Empowering deep neural quantum states through efficient optimization},
  author={Chen, Ao and Heyl, Markus},
  journal={Nature Physics},
  volume={20},
  number={9},
  pages={1476--1481},
  year={2024},
  doi={10.1038/s41567-024-02566-1}
}

@article{rende2024simple,
  title={A simple linear algebra identity to optimize large-scale neural network quantum states},
  author={Rende, Riccardo and Viteritti, Luciano Loris and Bardone, Lorenzo and Becca, Federico and Goldt, Sebastian},
  journal={Communications Physics},
  volume={7},
  number={1},
  pages={260},
  year={2024},
  doi={10.1038/s42005-024-01732-4}
}

@article{goldshlager2024kaczmarz,
  title={A {K}aczmarz-inspired approach to accelerate the optimization of neural network wavefunctions},
  author={Goldshlager, Gil and Abrahamsen, Nilin and Lin, Lin},
  journal={Journal of Computational Physics},
  volume={516},
  pages={113351},
  year={2024},
  doi={10.1016/j.jcp.2024.113351}
}

@article{hukushima1996exchange,
  title={Exchange {M}onte {C}arlo method and application to spin glass simulations},
  author={Hukushima, Koji and Nemoto, Koji},
  journal={Journal of the Physical Society of Japan},
  volume={65},
  number={6},
  pages={1604--1608},
  year={1996},
  doi={10.1143/JPSJ.65.1604}
}

@article{viteritti2026thermodynamic,
  title={Approaching the Thermodynamic Limit with Neural-Network Quantum States},
  author={Viteritti, Luciano Loris and Rende, Riccardo and Sachdev, Subir and Carleo, Giuseppe},
  journal={arXiv preprint arXiv:2602.02665},
  year={2026}
}

@article{ferrenberg1988new,
  title={New {M}onte {C}arlo technique for studying phase transitions},
  author={Ferrenberg, Alan M. and Swendsen, Robert H.},
  journal={Physical Review Letters},
  volume={61},
  number={23},
  pages={2635--2638},
  year={1988},
  doi={10.1103/PhysRevLett.61.2635}
}

@article{Koziol2021,
  title = {Quantum-critical properties of the long-range transverse-field {Ising} model from quantum {Monte Carlo} simulations},
  author = {Koziol, J. A. and Langheld, A. and Kapfer, S. C. and Schmidt, K. P.},
  journal = {Phys. Rev. B},
  volume = {103},
  issue = {24},
  pages = {245135},
  year = {2021},
  doi = {10.1103/PhysRevB.103.245135}
}

@article{Botet1982,
  title = {Size Scaling for Infinitely Coordinated Systems},
  author = {Botet, R. and Jullien, R. and Pfeuty, P.},
  journal = {Phys. Rev. Lett.},
  volume = {49},
  pages = {478--481},
  year = {1982},
  doi = {10.1103/PhysRevLett.49.478}
}

@article{Binder1981,
  title = {Finite size scaling analysis of {I}sing model block distribution functions},
  author = {Binder, K.},
  journal = {Z. Phys. B},
  volume = {43},
  pages = {119--140},
  year = {1981},
  doi = {10.1007/BF01293604}
}

@article{Feynman1939,
  title = {Forces in Molecules},
  author = {Feynman, R. P.},
  journal = {Phys. Rev.},
  volume = {56},
  pages = {340--343},
  year = {1939},
  doi = {10.1103/PhysRev.56.340}
}

@article{vicentini2022netket,
  title={NetKet 3: Machine learning toolbox for many-body quantum systems},
  author={Vicentini, Filippo and Hofmann, Damian and Szab{\'o}, Attila and Wu, Dian and Roth, Christopher and Giuliani, Clemens and Pescia, Gabriel and Nys, Jannes and Vargas-Calder{\'o}n, Vladimir and Astrakhantsev, Nikita and others},
  journal={SciPost Physics Codebases},
  pages={007},
  year={2022}
}

@article{netket2:2019,
    title={NetKet: A machine learning toolkit for many-body quantum systems},
    author={Carleo, Giuseppe and Choo, Kenny and Hofmann, Damian and Smith, James ET and Westerhout, Tom and Alet, Fabien and Davis, Emily J and Efthymiou, Stavros and Glasser, Ivan and Lin, Sheng-Hsuan and Mauri, Marta and Mazzola, Guglielmo and Pereira, Christian B and Vicentini, Filippo},
    journal={SoftwareX},
    volume={10},
    pages={100311},
    year={2019},
    publisher={Elsevier},
    doi={10.1016/j.softx.2019.100311},
    url={https://www.sciencedirect.com/science/article/pii/S2352711019300974}
}

@misc{jax2018github,
  title = {{{JAX}}: Composable Transformations of {{Python}}+{{NumPy}} Programs},
  author = {Bradbury, James and Frostig, Roy and Hawkins, Peter and Johnson, Matthew James and Leary, Chris and Maclaurin, Dougal and Necula, George and Paszke, Adam and VanderPlas, Jake and {Wanderman-Milne}, Skye and Zhang, Qiao},
  year = {2018}
}

@misc{flax2020github,
  title = {Flax: {{A}} Neural Network Library and Ecosystem for {{JAX}}},
  author = {Heek, Jonathan and Levskaya, Anselm and Oliver, Avital and Ritter, Marvin and Rondepierre, Bertrand and Steiner, Andreas and {van Zee}, Marc},
  year = {2024}
}

\section*{End Matter}

\paragraph{Order-parameter exponents.}---
Our data also give access to the exponents $\beta$ and $z$. We extract $2\beta/\nu$ and $1/\nu$ from the collapse of
\begin{equation}\label{eq:Mz2_scaling}
\langle M_z^2\rangle(h,L)=L^{-2\beta/\nu}\,\Phi\big[(h/h_c-1)\,L^{1/\nu}\big]
\end{equation}
over $L=64-256$, with $h_c$ from the Binder cumulant (Supplemental Material, Sec.~\ref{sup:gs_prop}). The exponents are the values for which the curves $L^{2\beta/\nu}\langle M_z^2\rangle$, plotted against $(h/h_c-1)L^{1/\nu}$, fall best onto a single curve. The dynamical exponent $z$ follows from $2\beta/\nu=d+z-2+\eta$, with $\eta=\max(3-\alpha,1/4)$ from the Sak criterion~\cite{Sak1973}.

\begin{figure}[t]
\centering
\includegraphics[width=\linewidth]{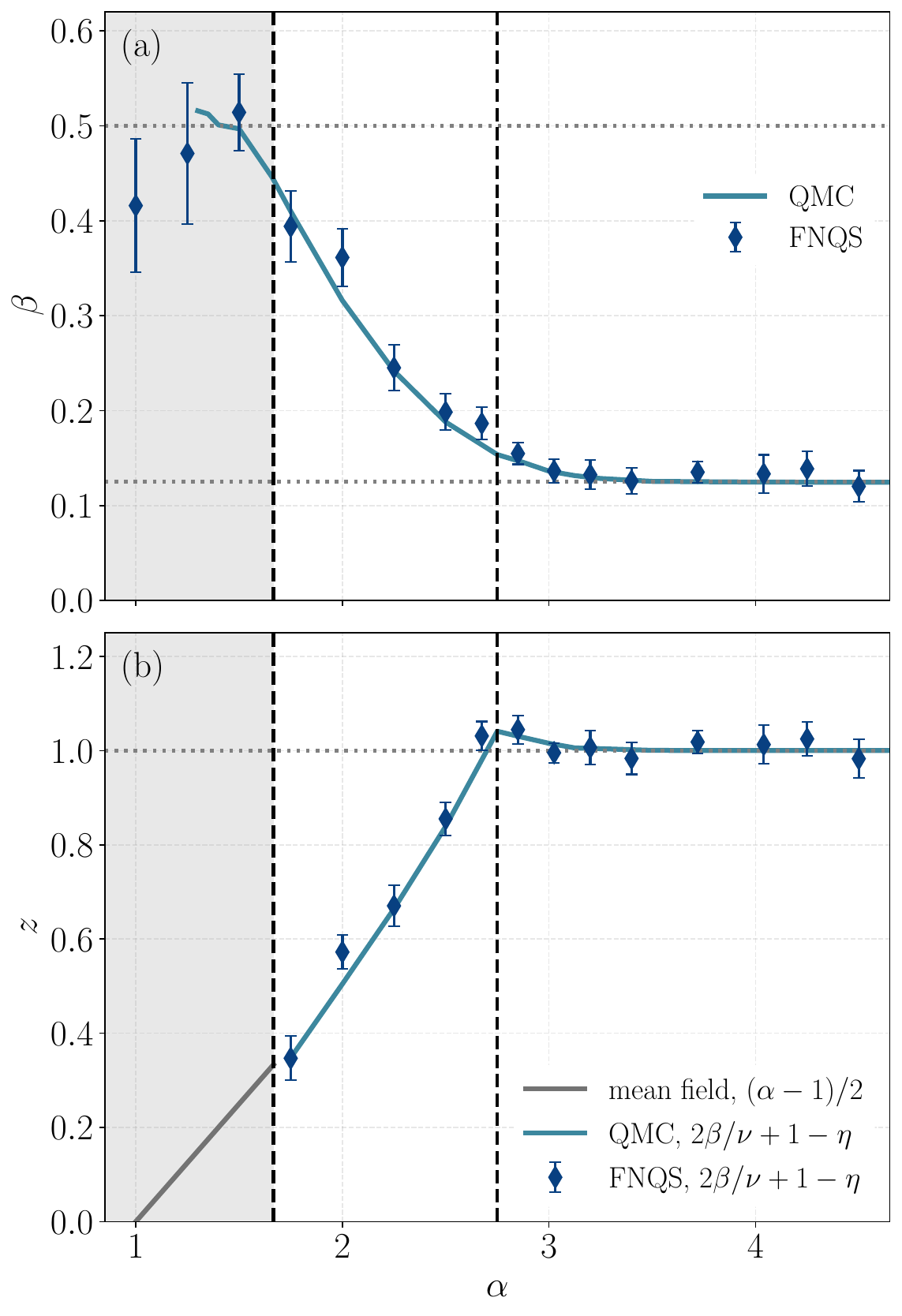}
\caption{(a) $\beta$ and (b) $z$ from the collapse of $\langle M_z^2\rangle$, compared with quantum Monte Carlo~\cite{Koziol2021} (solid lines). Gray line: mean-field $z=(\alpha-1)/2$. Dotted lines: mean-field and short-range values. Shaded: mean-field regime. Dashed lines: $\alpha=5/3$ and $\alpha^*=11/4$.}
\label{fig:beta_z}
\end{figure}

For $\alpha>5/3$ both exponents agree with quantum Monte Carlo~\cite{Koziol2021} (Fig.~\ref{fig:beta_z}): $\beta$ decreases to the short-range value $1/8$, and $z$ grows from the mean-field value $1/3$ at $\alpha=5/3$ to $z=1$ at $\alpha^*$. In the mean-field regime (shaded) the collapse is not reliable.

\clearpage
\onecolumngrid
\begin{center}
\textbf{\large Supplemental Material}
\end{center}
\setcounter{section}{0}
\renewcommand{\thesection}{S\arabic{section}}
\renewcommand{\theequation}{S\arabic{equation}}
\setcounter{equation}{0}
\renewcommand{\thefigure}{S\arabic{figure}}
\setcounter{figure}{0}
\raggedbottom
\renewcommand{\topfraction}{0.9}
\renewcommand{\bottomfraction}{0.8}
\renewcommand{\textfraction}{0.1}
\renewcommand{\floatpagefraction}{0.8}
\setcounter{topnumber}{3}
\setcounter{totalnumber}{4}

\section{FNQS architecture and training}
\label{sup:FNQS}
\begin{figure}[!hb]
\centering
\includegraphics[width=1\linewidth]{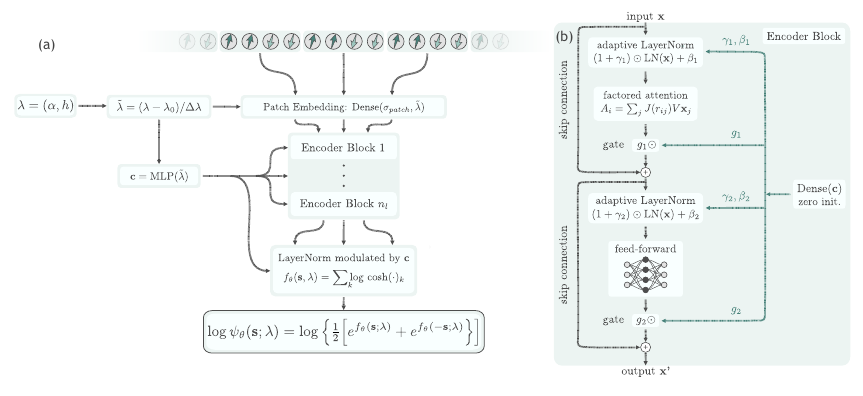}
\caption{FNQS architecture. (a) The rescaled couplings $\tilde\lambda$ are concatenated to every patch of $b=4$ spins and embedded by a dense layer into $n=L/b$ tokens, which pass through $4$ conditioned encoder blocks and the output head; $\tilde\lambda$ is also mapped by a perceptron to the conditioning vector $\mathbf{c}$, used by every block and by the output LayerNorm. The output $f_\theta$ is evaluated on $\mathbf{s}$ and $-\mathbf{s}$, so that the amplitude is symmetric under the global spin flip. (b) Conditioned encoder block (adaLN-Zero): $\mathbf{c}$ sets the scales $\gamma$, shifts $\beta$ and gates $g$ around the token mixer (factored attention) and the feed-forward network, each with a residual connection.}
\label{fig:S_model}
\end{figure}

The FNQS ansatz is based on a transformer architecture that takes as input both the spin configuration $\mathbf{s}=(\sigma_1,\dots,\sigma_L)$ and the Hamiltonian parameters $\lambda=(\alpha, h)$ (Fig.~\ref{fig:S_model}). Before entering the network, the couplings are rescaled to
\begin{equation}
\tilde\lambda=\frac{\lambda-\lambda_0}{\Delta\lambda}
\end{equation}
which maps the trained ranges $h\in[0.5,3]$ and $\alpha\in[0.75,4.5]$ onto $[-1,1]$, so that both inputs are of order one and on the same scale. The Hamiltonian parameters are then embedded at the token level: the spin configuration is partitioned into $N_{\rm patches}=L/b$ patches of $b$ spins, $\tilde\lambda$ is concatenated to each patch, and the result is passed through a dense layer.

Since a single network has to describe qualitatively different states across the phase diagram, the couplings do not enter only at the input, but also modulate every encoder block through adaptive layer normalization (adaLN-Zero~\cite{peebles2023scalable}). A small perceptron maps $\tilde\lambda$ to a conditioning vector $\mathbf{c}$, which sets the shift $\beta$, the scale $\gamma$ and the gate $g$ of each block,
\begin{equation}
\mathbf{x}\leftarrow\mathbf{x}+g\odot\mathrm{F}\big[(1+\gamma)\odot\mathrm{LN}(\mathbf{x})+\beta\big],
\end{equation}
where $\mathrm{F}$ is either the token mixer or the feed-forward network. The maps from $\mathbf{c}$ are initialized to zero, so that every block starts as the identity. The token mixer is the factored attention of Refs.~\cite{Viteritti_2023,Rende_2025}, a learned translation-invariant kernel of the offset between tokens. Finally, since at finite $L$ the ground state is even under the parity $\prod_i\sigma^x_i$, the amplitude is symmetrized explicitly,
\begin{equation}
\psi_\theta(\mathbf{s};\lambda)=\tfrac12\Big[e^{f_\theta(\mathbf{s};\lambda)}+e^{f_\theta(-\mathbf{s};\lambda)}\Big],
\end{equation}
with $f_\theta$ the output of the transformer. In this way the network cannot collapse onto one of the two symmetry-broken states in the ordered phase, and the susceptibilities are measured directly on the trained state. The transformer architecture is configured with $n_{\rm layers}=4$, $d_{\rm model}=64$, $n_{\rm heads}=8$, and a patch size of $4$.

\begin{figure}[htbp]
\centering
\includegraphics[width=\linewidth]{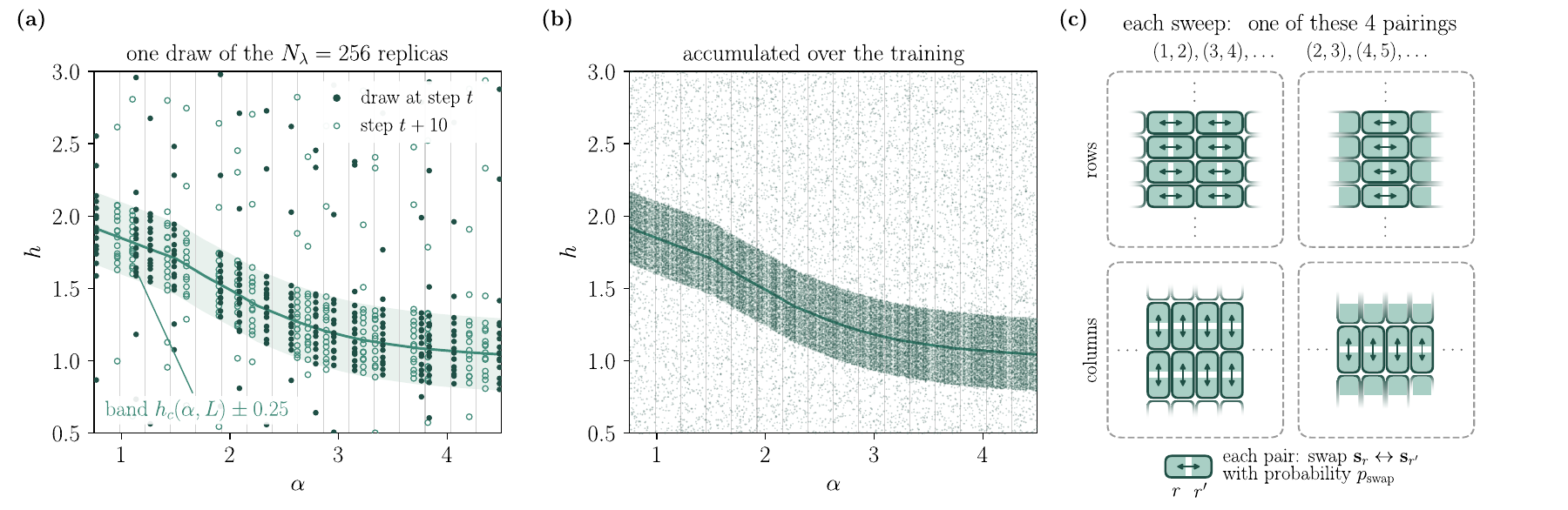}
\caption{Coupling sampling during training. (a) Stratified distribution of the $256$ replicas, with $75\%$ concentrated around the estimated critical line. (b) Coupling values accumulated over training, showing coverage of the full parameter space. (c) Replica exchange, shown on a $4\times4$ corner of the $16\times16$ layout (rows: bins of $\alpha$; columns: bins of $h$, ordered by their center). The four possible pairings of neighbors: along the rows or along the columns, paired as $(1,2),(3,4),\dots$ or $(2,3),(4,5),\dots$. After each sweep only one of them, chosen at random, is used, and every pair $(r,r')$ of that pairing (rounded box) independently swaps its configurations, $\mathbf{s}_r\leftrightarrow\mathbf{s}_{r'}$, with probability $p_{\rm swap}$; boxes cut by the edge continue outside the corner, and replicas without a box are not paired in that pairing.}
\label{fig:S_couplings}
\end{figure}

\paragraph*{Training protocol.}---
We train the FNQS using multi-Hamiltonian Stochastic Reconfiguration, with $N_\lambda=256$ replicas arranged in a $16\times16$ layout. Couplings are resampled every $10$ iterations according to Fig.~\ref{fig:S_couplings}. Each row shares an $\alpha$ drawn uniformly from one of $16$ equal bins spanning $[0.75,4.5]$. Within each row, $12$ replicas sample $h$ from equal bins covering $h_c(\alpha,L)\pm0.25$, while the remaining $4$ cover $h\in[0.5,3]$. 
This stratification concentrates $75\%$ of the replicas near criticality while covering the full phase diagram. Resampling ensures that training explores a continuum of couplings, as required for accurate derivatives of the wavefunction.

The SR update uses the minSR formulation of Refs.~\cite{chen2024empowering,rende2024simple}, with SPRING momentum $\mu=0.9$ \cite{goldshlager2024kaczmarz}. The learning rate follows a cosine schedule from $\eta_0=5\times10^{-2}$ to $\eta_T=2.5\times10^{-2}$ (step norm clipped at 0.3), while the diagonal shift decreases exponentially from $\delta_0=10^{-3}$ to $\delta_T=10^{-4}$. 
\paragraph*{Monte Carlo sampling.}---
Each replica uses $8$ Markov chains, yielding $64$ samples per iteration ($8$ per chain), separated by one sweep of $L$ proposals. The total batch size is therefore $N_s=N_\lambda\times64=16384$. In addition to single-spin flips, the flip of a segment of random length $\ell\in[2,L/2]$ and position is proposed with probability $0.1$ and accepted with the Metropolis probability
\begin{equation}
p_{\mathrm{acc}}=\min\left(1,\left|\frac{\psi_\theta(\mathbf{s}')}{\psi_\theta(\mathbf{s})}\right|^2\right).
\end{equation}
These nonlocal moves improve sampling in the ordered phase by displacing domain walls and modifying their separations.

We also exchange configurations between neighboring replicas after each sweep. There are four ways of grouping the replicas of the $16\times16$ layout into disjoint pairs of neighbors: along the rows, pairing columns $(1,2),(3,4),\dots$ or columns $(2,3),(4,5),\dots$, and along the columns in the same two ways [Fig.~\ref{fig:S_couplings}(c)]. After each sweep, only one of these four pairings is used, chosen at random, so that over many sweeps every replica exchanges with all its neighbors. All the pairs of the chosen pairing then attempt an exchange at the same time and independently: for each pair $(r,r')$, the $k$-th Markov chain of $r$ and the $k$-th chain of $r'$ swap their spin configurations, while each replica keeps its couplings, with probability
\begin{equation}
p_{\mathrm{swap}}=\min\left(1,
\frac{|\psi_\theta(\mathbf{s}_{r'};\lambda_r)
\psi_\theta(\mathbf{s}_r;\lambda_{r'})|^2}
{|\psi_\theta(\mathbf{s}_r;\lambda_r)
\psi_\theta(\mathbf{s}_{r'};\lambda_{r'})|^2}
\right).
\end{equation}
This replica-exchange scheme extends parallel tempering to coupling space \cite{hukushima1996exchange}, facilitating sampling across ordered and paramagnetic regions at negligible additional sampling cost.

\paragraph*{Training across system sizes.}---
Most FNQS parameters are independent of $L$; only the factored-attention kernels $J_{\rm head}(s)$ depend on the number of tokens $n=L/b$. To initialize a larger system, we copy all size-independent parameters and extend each kernel to the larger ring.
The short-range part, $|s|\leq n/4$ with $n$ the number of tokens of the smaller network, is retained, while the tail is stretched over the larger ring by linear interpolation and rescaled to approximately preserve its sum. This transfers the learned distance dependence without imposing a prescribed functional form.
We train for $6000$ iterations at $L\leq 64$, $5000$ iterations at $L=96$ and $4000$ iterations for $L\geq 128$. 

Ref.~\cite{viteritti2026thermodynamic} introduces Spatial Attention to account for the distance dependence of attention on large lattices. The attention coefficients are reweighted by an exponential kernel $e^{-\gamma d}$, where $d$ is the distance between lattice sites and $\gamma$ is a learnable inverse length scale for each head. In our case, the interactions decay as a power-law and $\chi_{\alpha\alpha}$ is sensitive to long-range features of the variational state. We therefore transfer the learned attention kernels from smaller to larger systems, retaining their long-range structure while allowing them to adapt during further training.

\section{Monte Carlo estimator of the Quantum Fisher Information Matrix}
\label{sup:mc_est}
In this section, we discuss some details about the computation of the Quantum Fisher Information Matrix (QFIM) across the $(\alpha,h)$ phase diagram. The foundation model provides a continuous mapping between the Hamiltonian parameters and the variational state $|\psi_\theta(\alpha, h)\rangle$, and for each point, we retrieve the corresponding state without local re-optimization. The QFIM is computed as the covariance of the local logarithmic derivatives $O_\mu(\mathbf{s})=\partial_\mu\log\psi_\theta(\mathbf{s};\lambda)$ with respect to the Hamiltonian parameters $\lambda=(\alpha, h)$,
\begin{equation}
\chi_{\mu\eta}=\mathrm{Re}\,\mathbb{E}_{\mathbf{s}\sim p_\theta(\mathbf{s})}\big[\Delta O^*_\mu(\mathbf{s})\,\Delta O_\eta(\mathbf{s})\big],\qquad \Delta O_\mu(\mathbf{s})=O_\mu(\mathbf{s})-\mathbb{E}_{p_\theta}[O_\mu].
\end{equation}
To locate the maxima of $\chi_{\mu\mu}(h)$ precisely, we exploit the fact that the FNQS amplitude is available at any value of the couplings: the samples drawn at a few reference fields $h_a$ are reweighted to nearby fields using the FNQS amplitudes evaluated at the target and reference fields~\cite{ferrenberg1988new},
\begin{equation}
\langle A\rangle_h=\frac{\sum_{\mathbf{s}}w_h(\mathbf{s})\,A(\mathbf{s};h)}{\sum_{\mathbf{s}}w_h(\mathbf{s})},\qquad
w_h(\mathbf{s})=\frac{|\psi_\theta(\mathbf{s};\alpha,h)|^2}{|\psi_\theta(\mathbf{s};\alpha, h_a)|^2},
\end{equation}
which gives $\chi_{\mu\mu}(h)$ on a dense grid of fields around the peak. 

\section{Ground-state properties}
\label{sup:gs_prop}
\begin{figure}[tbp]
\centering
\includegraphics[width=0.75\linewidth]{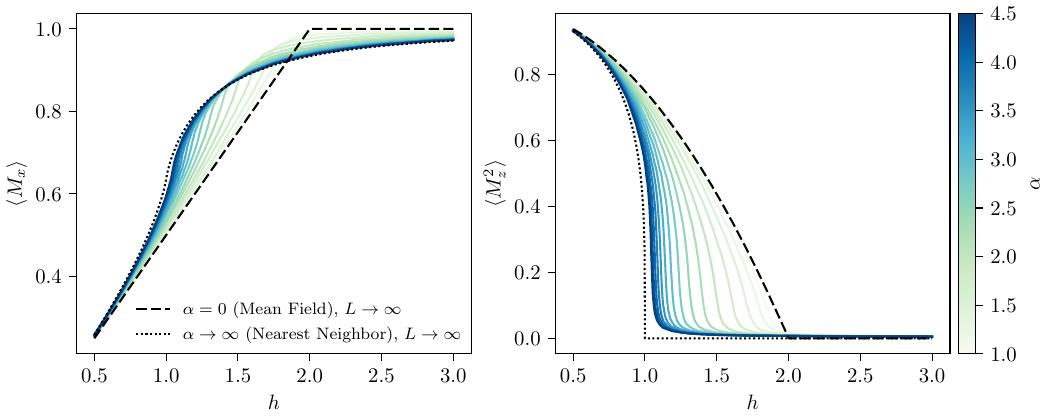}
\caption{Transverse magnetization $\langle M_x\rangle$ (left) and squared longitudinal magnetization $\langle M_z^2\rangle$ (right) as a function of $h$ at $L=256$ for $1\leq\alpha\leq4.5$ (color scale). Black lines show the exact solutions in the thermodynamic limit for the mean-field limit ($\alpha\to0$, dashed) and the nearest-neighbor Ising chain ($\alpha\to\infty$, dotted). The FNQS data interpolate smoothly between these limits.}
\label{fig:S_magnetization}
\end{figure}

As a validation of the FNQS ansatz, we verify that the ground-state observables reproduce the expected behavior across the full $(\alpha,h)$ parameter space. Figure~\ref{fig:S_magnetization}(left) shows the transverse magnetization $\langle M_x\rangle=L^{-1}\sum_i\langle\sigma^x_i\rangle$ as a function of the transverse field $h$ for various values of $\alpha$ at $L=256$, and Fig.~\ref{fig:S_magnetization}(right) the squared longitudinal magnetization $\langle M_z^2\rangle=L^{-2}\sum_{i,j}\langle\sigma^z_i\sigma^z_j\rangle$, which serves as the ferromagnetic order parameter. For all values of $\alpha$, the FNQS data interpolate smoothly between the two exact limits, the mean-field solution ($\alpha\to0$) and the nearest-neighbor Ising chain ($\alpha\to\infty$), and the order parameter drops at a critical field $h_c(\alpha)$ that shifts from $h_c\approx2$ at small $\alpha$ to $h_c\approx1$ at large $\alpha$, in agreement with known results~\cite{Koziol2021}.

\begin{figure}[tbp]
\centering
\includegraphics[width=0.9\linewidth]{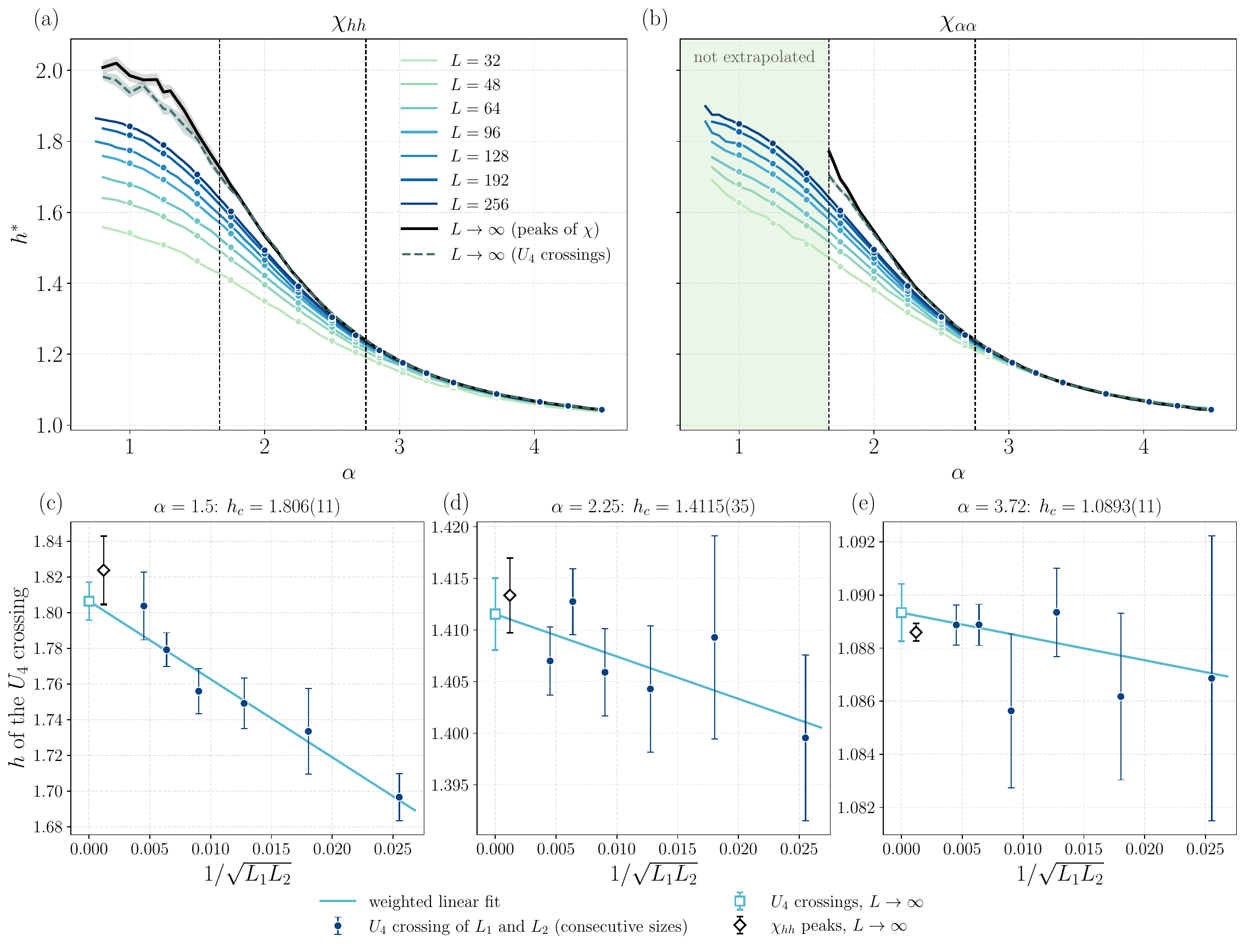}
\caption{Critical field. (a,b) Position $h^*$ of the maximum of $\chi_{hh}$ (a) and $\chi_{\alpha\alpha}$ (b) as a function of $\alpha$ for $L=32-256$ (lines: $(\alpha,h)$ grid; dots: dedicated scans of the peaks), with the critical field $h_c(\alpha)$ extrapolated from the peak positions (solid black) and from the crossings of the Binder cumulant (dashed); the bands are the errors of the extrapolations. For $\chi_{\alpha\alpha}$ no extrapolation is performed on the mean-field side, $\alpha<5/3$ (shaded region, see text). Vertical dashed lines: $\alpha=5/3$ and $11/4$. (c-e) Crossings of $U_4(h)$ of consecutive sizes as a function of $1/\sqrt{L_1L_2}$ at $\alpha=1.5$, $2.25$ and $3.72$, one per regime, with the weighted linear fit and the extrapolated value (square), compared with the extrapolation of the $\chi_{hh}$ peaks (diamond).}
\label{fig:S_critical}
\end{figure}

\paragraph*{Critical field.}---
The critical line $h_c(\alpha)$ is estimated from the finite-size drift of the
susceptibility peaks and, independently, from the Binder cumulant
(Fig.~\ref{fig:S_critical}).  
At a continuous
transition the peak approaches the critical field as
\begin{equation*}
h^*(L)=h_c+a\,L^{-x},
\end{equation*}
with shift exponent $x=1/\nu$ at leading order. The two ends of the phase
diagram bracket its expected range: $x=1$ in the short-range regime, where
$\nu_{\rm SR}=1$, and $x=2/3$ on the mean-field
side~\cite{Botet1982,Dusuel2004Finite}.
Since $\nu(\alpha)$ is not known exactly in the intermediate regime, and corrections
to scaling modify the effective exponent over the accessible sizes, we leave
$x$ free at every $\alpha$ and use these values only as a reference. 

\begin{figure}[htbp]
\centering
\includegraphics[width=\linewidth]{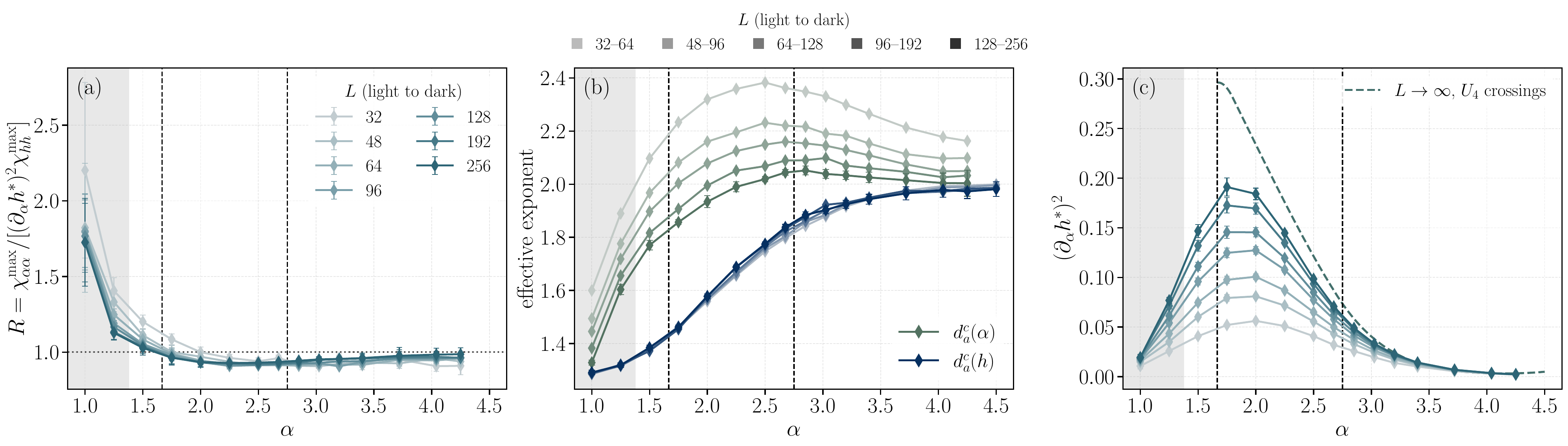}
\caption{Rank-one structure at the susceptibility peaks. (a) $R=\chi_{\alpha\alpha}^{\max}/[(\partial_\alpha h^*)^2\chi_{hh}^{\max}]$ as a function of $\alpha$ for $L=32$-$256$ (light to dark), with $\partial_\alpha h^*$ the slope of the critical line $h_c(\alpha)$ at finite $L$. (b) Exponents of $\chi_{\alpha\alpha}^{\max}$ (green) and $\chi_{hh}^{\max}$ (blue) from fits over three consecutive sizes, from $L=32-64$ (light) to $L=128$-$256$ (dark). (c) $(\partial_\alpha h^*)^2$ for the sizes of (a), and the square of the slope $h_c'(\alpha)$ of the critical line extrapolated to $L\to\infty$ from the $U_4$ crossings, for $\alpha\geq5/3$. In the shaded region $R$ is far from one. Dashed lines: $\alpha=5/3$ and $\alpha^*=11/4$.}
\label{fig:S_rank1}
\end{figure}

For $\chi_{\alpha\alpha}$ the extrapolation requires more care. Since the critical field depends on $\alpha$, varying $\alpha$ at fixed $h$ also moves the system across the critical line, and close to it $\chi_{\alpha\alpha}\simeq h_c'(\alpha)^2\chi_{hh}$ [Eq.~\eqref{eq:rank1}]~\cite{PhysRevLett.99.095701,DiFresco2022}. We check this with the ratio $R=\chi_{\alpha\alpha}^{\max}/[(\partial_\alpha h^*)^2\chi_{hh}^{\max}]$, which stays close to one and nearly independent of $L$ for $\alpha\geq3/2$ [Fig.~\ref{fig:S_rank1}(a)]. At finite $L$, $\chi_{\alpha\alpha}^{\max}$ therefore grows faster than $\chi_{hh}^{\max}$ only because the squared slope $(\partial_\alpha h^*)^2$ still increases with $L$ [Fig.~\ref{fig:S_rank1}(b,c)]. As $L\to\infty$ the slope converges to the finite $h_c'(\alpha)$, and the two susceptibilities scale with the same exponent, $d_a^c(\alpha)=d_a^c(h)$: consistently, the gap between the two exponents shrinks as the fit window moves to larger sizes, and it is smallest for $\alpha\gtrsim3.4$, where the slope has already converged at $L=256$. At smaller $\alpha$ the non-critical contribution to $\chi_{\alpha\alpha}$, which grows more slowly than the critical one, $\propto L^{4/3}$ on the mean-field side, is still comparable to it at the accessible sizes: $R$ grows and the peak of $\chi_{\alpha\alpha}$ drifts away from the critical line. We therefore extrapolate $\chi_{\alpha\alpha}$ only for $\alpha\geq5/3$ [white region in Fig.~\ref{fig:S_critical}(b)] and take $h_c$ from $\chi_{hh}$ throughout.

\begin{figure}[htbp]
\centering
\includegraphics[width=\linewidth]{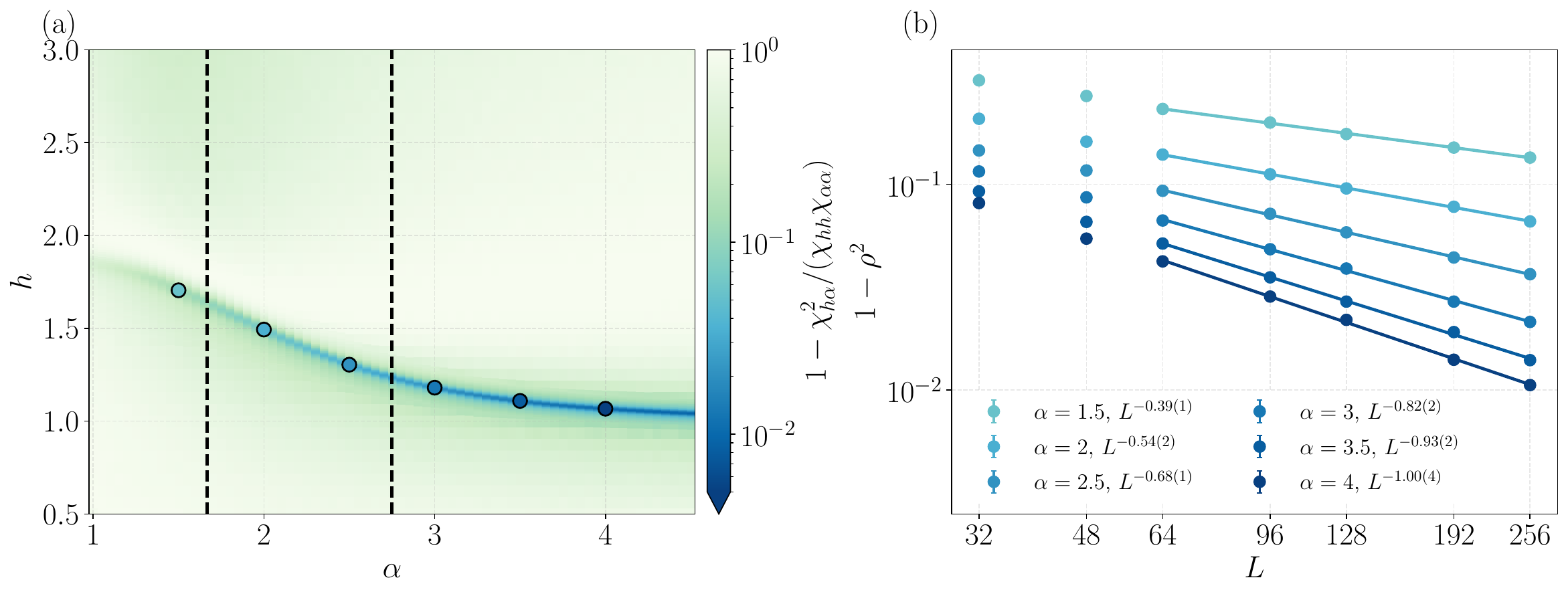}
\caption{Rank-one structure of $\chi_{\mu\eta}$. (a) $1-\rho^2=1-\chi_{h\alpha}^2/(\chi_{hh}\chi_{\alpha\alpha})$ in the $(\alpha,h)$ plane at $L=256$ (logarithmic color scale); it vanishes for a rank-one tensor. Dashed lines: $\alpha=5/3$ and $\alpha^*=11/4$. Circles: points on the critical line where the curves of (b) are taken. (b) $1-\rho^2$ at the peak of $\chi_{hh}$ as a function of $L$ for selected $\alpha$, with power-law fits over $L=64$ to $256$ (exponents in the legend, with their fit errors). For $\alpha<3/2$ the decay is slow ($\propto L^{-0.39}$ at $\alpha=1.5$) and the vanishing of $1-\rho^2$ is not resolved at the accessible sizes.}
\label{fig:S_det}
\end{figure}

As an independent estimate we use the Binder cumulant~\cite{Binder1981},
\begin{equation*}
U_4=1-\frac{\langle M_z^4\rangle}{3\langle M_z^2\rangle^2},
\qquad
M_z=\frac{1}{L}\sum_i\sigma_i^z,
\end{equation*}
whose curves for different sizes cross at a field
that approaches $h_c$ as $L\to\infty$. We extrapolate the crossings of
consecutive sizes linearly in $1/\sqrt{L_1L_2}$ [Fig.~\ref{fig:S_critical}(c-e)].
The resulting $h_c$ agrees with the one from $\chi_{hh}$ in the long-range and short-range regimes, while on the mean-field side, both estimates suffer from slow
finite-size corrections [Fig.~\ref{fig:S_critical}(a)]. 

\section{Validation}
\label{sup:validation}
\begin{figure}[htbp]
\centering
\includegraphics[width=0.55\linewidth]{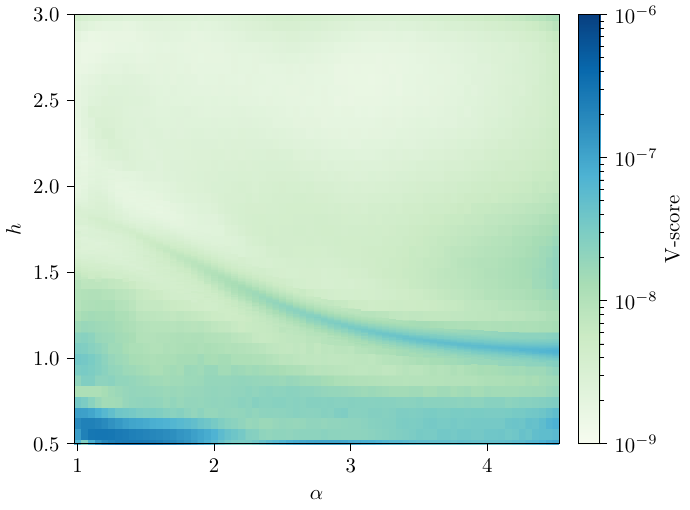}
\caption{V-score in the $(\alpha,h)$ plane for the FNQS at $L=256$, $1\leq\alpha\leq4.5$ (logarithmic color scale). The accuracy remains high across the whole parameter space, with the largest values deep in the ordered phase and along the critical line $h_c(\alpha)$.}
\label{fig:S_vscore}
\end{figure}

To assess the accuracy of the variational ground states we use the V-score~\cite{Wu_2024}, $V=L\,\mathrm{Var}(E)/E^2$, shown in Fig.~\ref{fig:S_vscore} for $L=256$. The accuracy remains high across the whole parameter space, with values of at most $3\times10^{-7}$ and a median of $8\times10^{-9}$ for $1\leq\alpha\leq4.5$. The V-score is largest along the critical line $h_c(\alpha)$, where the ground state is most entangled, and deep in the ordered phase. As a further check, a network trained with the same recipe at $L=24$ reproduces the exact susceptibilities: the median deviation from exact diagonalization is $1\%$, consistent with the statistical errors, and the peak heights agree within $0.1\%$ (median over $\alpha$).

\begin{figure}[htbp]
\centering
\includegraphics[width=\linewidth]{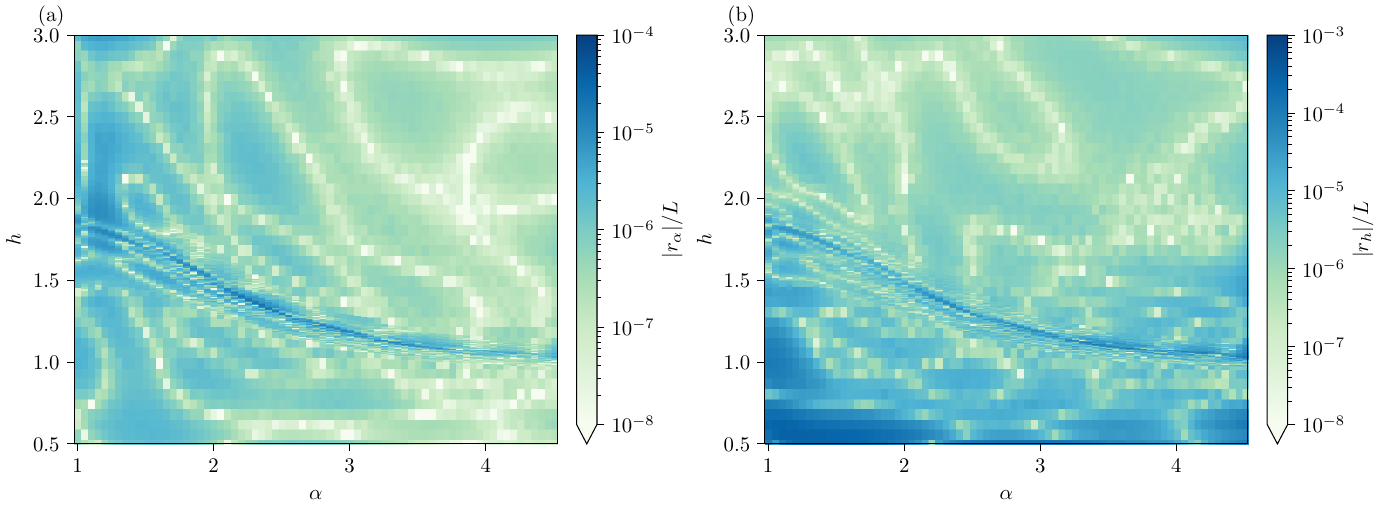}
\caption{Hellmann-Feynman residuals (a) $|r_\alpha|/L$ and (b) $|r_h|/L$ in the $(\alpha,h)$ plane for the FNQS at $L=256$, $1\leq\alpha\leq4.5$ (logarithmic color scale; values below $10^{-8}$ in the lightest color). The light curves are the zeros of $r_\mu$, where it changes sign.}
\label{fig:S_hf}
\end{figure}

Since the QFIM is built from the logarithmic derivatives $O_\mu$, we also check them through the Hellmann-Feynman residuals $r_\mu=\partial_\mu\langle H\rangle-\langle\partial_\mu H\rangle=2\,\mathrm{Re}\,\mathrm{Cov}(O_\mu,E_{\rm loc})$, with $E_{\rm loc}(\mathbf{s})=\langle\mathbf{s}|H|\psi_\theta\rangle/\langle\mathbf{s}|\psi_\theta\rangle$, which vanish for an exact eigenstate by the Hellmann-Feynman theorem~\cite{Feynman1939}. At $L=256$ (Fig.~\ref{fig:S_hf}) their medians are $|r_\alpha|/L\simeq7\times10^{-7}$ and $|r_h|/L\simeq3\times10^{-6}$, typically four to five orders of magnitude below $|\langle\partial_\mu H\rangle|/L$, and, as for the V-score, the largest values lie along the critical line and, for $r_h$, deep in the ordered phase.

\end{document}